\documentclass[11pt,showpacs,preprintnumbers,superscriptaddress,amsmath,amssymb,nofootinbib]{revtex4}
\usepackage{graphicx}% Include figure files
\usepackage{dcolumn}% Align table columns on decimal point
\usepackage{bm}% bold math
\usepackage{amssymb}
\usepackage{amsmath}
\usepackage{epsfig}    
\usepackage{color}
\usepackage{slashed}
\usepackage{hhline}
\usepackage{ulem}
\usepackage{tikz-feynman}
 
\def\be{\begin{equation}}
\def\ee{\end{equation}}
\newcommand{\bea}{\begin{eqnarray}}
\newcommand{\eea}{\end{eqnarray}}
\newcommand{\nn}{\nonumber}

\begin{document}

%{\begin{flushright}{APCTP Pre2023 - 0XX}\end{flushright}}

%%%%%%%%%
\title{Ring neutrino mass model of a non-holomorphic modular $A_4$ symmetry}

%\preprint{KYUSHU-HET-268}

\author{Hatsume Chujo}
\email{r25nmc6vn@ous.jp}
\affiliation{Graduate School of Science and Engineering, Okayama University of Science, Okayama, 700-0005, Japan}

\author{ Shilpa Jangid}
\email{shilpajangid123@gmail.com}
\affiliation{Shiv Nadar IoE Deemed to be University, Gautam Buddha Nagar, Uttar Pradesh, 201314, India}

\author{Keiko I. Nagao}
\email{nagao@ous.ac.jp}
\affiliation{Department of Physics, Okayama University of Science, Okayama, 700-0005, Japan}

\author{Hiroshi Okada}
\email{hiroshi3okada@htu.edu.cn}
\affiliation{Department of Physics, Henan Normal University, Xinxiang 453007, China}

\date{\today}

\begin{abstract}

We propose a two-loop extension of the Ma model based on a non-holomorphic modular $A_4$ symmetry. The modular symmetry determines the lepton flavor structure and guarantees dark matter (DM) stability as its remnant symmetry, without ad hoc discrete symmetries. The two-loop suppression and the radiative generation of the effective quartic coupling naturally explain the smallness of neutrino masses. We perform a $\chi^2$ global analysis of the lepton sector using NuFit 6.1, charged-lepton masses, cLFV constraints, and lepton anomalous magnetic dipole moments, and identify viable benchmark points for both normal and inverted hierarchies with highly predictive correlations among $\tau$, the Majorana CP phases, and $\langle m_{ee}\rangle$. We investigate two fermionic DM candidates, the lightest right-handed neutrino $X_R$ and a new neutral fermion $f$. The $X_R$ DM scenario reproduces the observed relic density via coannihilation while evading direct and indirect detection bounds, whereas the thermal $f$ DM scenario faces tension with the LZ direct detection limit, requiring resonant or non-thermal production. We also discuss how non-standard neutrino-DM interactions can relax the cosmological bound on $\sum m_\nu$. The model provides clear targets for upcoming cLFV, neutrinoless double beta decay, and DM searches.
%$A_4$
%%%%%%%%%%%%%%%%%%%%%%%%%%
 %
 \end{abstract}
\maketitle
\newpage
\section{Introduction}
\label{sec:intro}

The origin of the neutrino mass scale is one of the most profound mysteries in particle physics. In the Standard Model (SM), neutrinos are exactly massless, whereas neutrino oscillation experiments have established that they have nonzero and extremely small masses. The fact that neutrino masses are unnaturally light compared with the other three-fermion sectors, namely the charged-lepton and quark sectors, strongly suggests that their origin lies in physics beyond the Standard Model (BSM). Understanding why neutrino masses are so small, and why their mixing pattern is so peculiar, is therefore one of the central motivations for BSM physics.

The theoretical understanding of dark matter (DM) is equally important. A variety of ideas and experiments have been pursued to identify the nature of DM, including direct detection, indirect detection, and collider searches. However, DM, like neutrinos, carries no electric charge, and this neutrality makes its direct detection extremely challenging; consequently, no direct discovery has been made so far. 
This situation motivates us to consider a framework in which the neutrino mass generation and DM are intimately connected, so that the same new physics explains both unresolved problems simultaneously.

A particularly simple and elegant model that incorporates these unresolved particles is the Ma model~\cite{Ma:2006km}. In this model, neutrino masses are generated only at the one-loop level, so that their smallness is naturally explained by the loop suppression together with the smallness of the relevant couplings. Moreover, the particles circulating in the loop are odd under a commutative discrete symmetry such as $Z_2$, and the lightest among them can be identified as DM. Thus, the origin of neutrino mass generation can be attributed to DM, and the stability of DM is ensured by the same symmetry that forbids the tree-level neutrino mass term. This close connection between neutrino masses and DM makes the Ma model one of the most attractive minimal frameworks for reconciling neutrino oscillation data with the observed DM relic density.

In the original Ma model, however, the smallness of neutrino masses relies on a relatively small quartic coupling, usually denoted by $\lambda_5$, in the scalar potential. Although this is technically natural in the sense of 't Hooft, the required hierarchy between $\lambda_5$ and the other quartic couplings is not explained within the model. It is therefore desirable to construct a framework in which such a small coupling is generated radiatively, so that a more natural parameter hierarchy is realized.

In this paper, we propose an extension of the Ma model in which neutrino masses are generated at the two-loop level~\cite{Aoki:2013gzs, CarcamoHernandez:2026pis, Okada:2026upm}. 
In this framework, the quartic coupling $\lambda_5$, which has to be relatively small in the original Ma model, is also generated through loops, realizing a more natural parameter hierarchy. To construct these loops, we introduce a new Majorana fermion $f$ in addition to the right-handed Majorana fermions $N_R$, which provides a rich framework for fermion DM candidates. 
Since these two new Majorana fermions can serve as DM, 
the model offers a variety of DM scenarios with different annihilation processes and phenomenological signatures.~\footnote{
Even though we have two types of bosonic DM candidate, we will not discuss them in our paper.}

Furthermore, to guarantee the stability of DM, we introduce the recently popular non-holomorphic modular $A_4$ symmetry~\cite{Qu:2024rns}.
\footnote{Non-holomorphic flavor models  have been discussed in Refs.~\cite{Ding:2024inn, Li:2024svh, Nomura:2024atp, Nomura:2024vzw, Nomura:2024nwh,Qu:2025ddz, Okada:2025jjo, Kobayashi:2025hnc, Loualidi:2025tgw, Nomura:2025ovm, Abbas:2025nlv, Nomura:2025raf,
Zhang:2025dsa, Priya:2025wdm, Kumar:2025nut, Dey:2025zld, Li:2025kcr, Nanda:2025lem, Okada:2025nap, Gao:2025jlw, Nasri:2026nbf, Majhi:2026jdk, Zhang:2026kyy, Priya:2026ehe, Abbas:2026siw, Cheshta:2026fls, Loualidi:2026pld, Li:2026ory, Behera:2026tmo, Zhang:2026wff}. 
} 
The stability of DM is ensured as a remnant symmetry of the modular $A_4$ symmetry, without imposing an ad hoc discrete symmetry by hand. This symmetry not only guarantees DM stability but also determines the flavor structure of the lepton sector. Namely, the drastic reduction of the number of Yukawa parameters makes the model highly predictive. Consequently, specific processes appear in DM pair production, and the model has the potential to contribute significantly to DM testability. We also perform a chi-square global analysis of the lepton sector, including neutrino oscillation data, charged-lepton masses, charged lepton flavor violations (cLFVs), and the lepton anomalous magnetic dipole moment, and identify the parameter regions that satisfy all the experimental constraints. Among them, we show benchmark points that also reproduce the observed DM relic density.

This paper is organized as follows. In Sec.~\ref{sec:model}, we describe the model setup, including the Higgs potential, fermion mass matrices, and lepton flavor observables. In Sec.~\ref{sec:dm}, we discuss fermion DM candidates and their relic density. In Sec.~\ref{sec:num}, we perform a chi-square global analysis of the lepton sector and present benchmark points satisfying the DM relic density. Section~\ref{sec:conclusion} is devoted to the summary and conclusions.

\section{Model setup}
\label{sec:model}

\begin{table}[t!]
\begin{tabular}{|c||c|c|c|c||c|c|c|c|c|}\hline\hline  
& ~$\overline{ L_L}$~ & ~$\ell_R$~ & ~$ N_R$~ & ~$f_L$~ & ~$H$~ & ~$\eta$~ & ~$S$ ~&~ {$\varphi$}~  \\\hline\hline 
%%%
$SU(2)_L$   & $\bm{2}$  & $\bm{1}$  & $\bm{1}$  & $\bm{1}$    & $\bm{2}$  & $\bm{2}$  & $\bm{1}$  & $\bm{1}$     \\\hline 
$U(1)_Y$    & $\frac12$  & $-1$ & $0$ & $0$ & $\frac12$  & $-\frac12$ & $0$ & $0$    \\\hline
$A_4$   & $\bm{3}$  & $ \bm{3} $  & $\bm{3}$ & $\bm{1}$ & $\bm{1}$  & $ \bm{1} $  & $\bm{1}$ & $\bm{1}$         \\\hline 
$-k_I$    & $-1/3$  & $1/3$ & $0$ & $7/6$ & $0$  & $1/3$ & $-1/3$ & $-7/3$      \\\hline
\end{tabular}
\caption{Charge assignments of our particle contents
under $SU(2)_L\otimes U(1)_Y \otimes A_4$ where $-k_I$ is the number of modular weight. }\label{tab:1}
\end{table}

Here, we explain our model.
We assign the SM leptons $L_L$ and $\ell_R$ to be triplet under $A_4$ with $1/3$ modular weight, where  concrete forms of the modular $A_4$ representations are presented in the Appendix A.
In addition, we introduce three right-handed neutral fermions $N_R$ under {$A_4$} triplet with zero modular weight,
and a left-handed neutral fermion $f_L$ under $A_4$ singlet with $7/6$ modular weight.
%%%
In boson sector, we add an isospin doublet inert boson $\eta$, an isospin singlet inert boson $S$, and an isospin singlet boson $\varphi$ with nonzero VEV after the spontaneous symmetry breaking.
$\eta$ has $-1/2$ hypercharge with $1/3$ modular weight, $S$ has $-1/3$ modular weight, and $\varphi$ has $-7/3$ modular weight.
All bosons are assigned to be trivial singlet under the $A_4$ symmetry, and the SM Higgs is denoted by $H$ that is totally neutral under the modular symmetry.
All particles and their assignments are summarized in  Table~\ref{tab:1}.
These assignments forbid several undesired terms.
For example, $\overline{ L_L} \tilde H N_R$, $\overline{N_R} f_L \varphi^{(*)}$, $(H\eta)^2$ 
%$\overline{N_R} f_L S^{(*)}$ 
are forbidden by the modular weight, where the first term allows the canonical seesaw neutrino mass matrix, the second one gives the mixing between $N_R$ and $f_L$ after developing VEV of $\varphi$, and the third one leads us to the original Ma model~\cite{Ma:2006km}. 
In addition, $(H\eta)\varphi^{q}$ ($q=0,1,2$), $S\varphi^{r}$ ($r=0,1,2,3$) are forbidden by the modular weights that maintain the inert feature for $\eta$ and $S$.

The renormalizable Lagrangian under the modular $A_4$ symmetry is given by
\begin{align}
{\cal L}_\ell =
 [Y^{(0)}_{1,3}\overline{ L_L} H  \ell_R] 
+
[Y^{(0)}_{1,3}\overline{ L_L} \eta N_R] 
+
[M_N %Y^{(0)}_{1,3}
\overline{N_R^C} N_R] 
+
a \overline{f_L^C} f_L S +
%[Y^{(-2)}_{1}\overline{f_L^C} f_L S] 
b \overline{f_L} f^C_L\varphi^*
%[Y^{(0)}_{1}\overline{f_L^C} f_L\varphi]
+{\rm h.c.},
\label{eq:lpy}
\end{align}
where  $Y_{A}^{(k_Y)}$ shows a non-holomorphic modular form with $A_4$ representation $A$ and modular weight $k_Y$, and $[\cdots]$ represents a trivial modular $A_4$ singlet ${\bm 1}$.
$M_N$ implicitly involves the modular Yukawa $Y^{(0)}_{1,3}$, as shown later.

$a$ and $ b$ respectively includes $Y^{(-2)}_{1} $ and $Y^{(0)}_{1}$.
These terms contribute to the nonzero neutrino mass matrix by providing the mass difference between the real and imaginary part of $S$ at one-loop level, which we explain in the Higgs potential.

\subsection{Higgs potential}

\begin{figure}[t]
\begin{center}
\begin{tikzpicture}
\begin{feynman}[large]
%%% definition of each vertex (and auxiliary points) %%%
\vertex (a2) {\(\eta-S\)};
\vertex [right=1.8cm of a2] (b2);
\vertex [right=3.0cm of b2] (c2);
\vertex [right=1.5cm of c2] (d2) {\(S-\eta\)};
\vertex [right=1.5cm of b2] (m2);
\vertex [above=1.3cm of m2] (e2);
\vertex [below=1.3cm of m2] (f2);
%\vertex [below left=0.7cm of b2] (hl2) {\(\langle H \rangle\)};
%\vertex [below right=0.7cm of c2] (hr2) {\(\langle H \rangle\)};
\vertex [above=0.5cm of e2] (vpal2) {\(\langle \varphi \rangle\)};
%\vertex [above right=0.7cm of e2] (vpar2) {\(\langle \varphi \rangle\)};
\vertex [below=0.5cm of f2] (vpl2) {\(\langle \varphi \rangle\)};
\diagram [medium] {
%%% define all lines and labels on propagators %%%
(a2) -- [scalar] (b2) -- [anti fermion, quarter left, edge label=\(f\)] (e2) -- [fermion, quarter left, edge label=\(f\)] (c2) -- [scalar] (d2),
(c2) -- [anti fermion, quarter left, edge label=\(f\)] (f2) -- [ fermion, quarter left, edge label=\(f\)] (b2),
%(b2) -- [scalar] (hl2),
%(c2) -- [scalar] (hr2),
%(vpal2) -- [scalar] (e2) -- [scalar] (vpar2),
(e2) -- [scalar] (vpal2),
(f2) -- [scalar] (vpl2),
};
\end{feynman}
\end{tikzpicture}
\end{center}
\vspace{-0.7cm}
\caption{One-loop diagram to provide the mass difference between $S_R$ and $S_I$. }
\label{fig:lam5-1lp}
\end{figure}
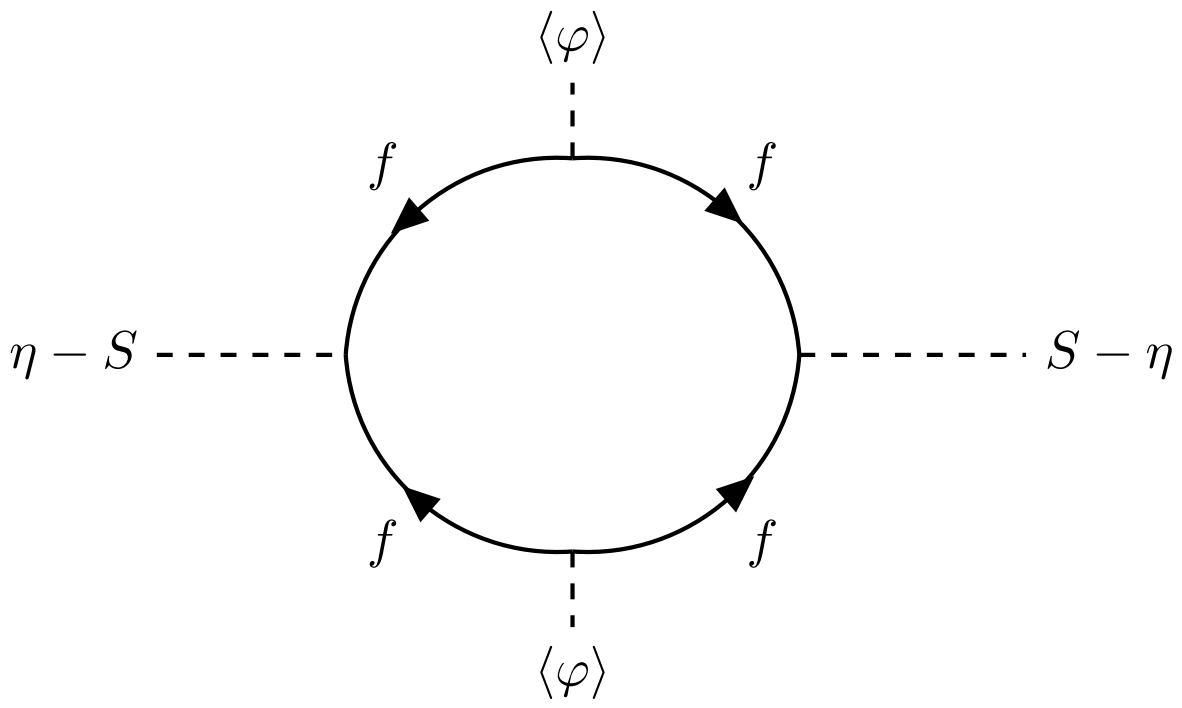

Under the modular $A_4$ symmetry, the renormalizable scalar potential $V$ is given by
    \begin{align}
&        -\mu_H^2  |H|^2  -\mu_\varphi^2  |\varphi|^2    +\mu_\eta^2  |\eta|^2    + \mu_S^2  |S|^2 
        +\mu_0(H\eta)S     \label{eq:pot_1} \\
%   +( \text{other trivial quartic terms}),
& +\frac14 \sum_{a=H,\eta,S,\varphi} \lambda_a |a|^4 
 +\sum_{a<b=H,\eta,S,\varphi} \lambda_{ab} |a|^2|b|^2  +\lambda'_{H\eta} |H \eta|^2
    \label{eq:pot_2}
    \end{align}
The isospin doublet scalars $H$ and $\eta$
%, and singlet $\varphi$ 
are respectively given by
\begin{equation}
H = \begin{pmatrix}w^+ \\ \frac{v+h'+i z}{\sqrt2} \end{pmatrix},
\quad
\varphi =\frac{v'+ r}{\sqrt2} ,
\quad
\eta = \begin{pmatrix}\eta_0 \\ \eta^- \end{pmatrix}
= \begin{pmatrix}\frac{\eta_R+i \eta_I}{\sqrt2} \\ \eta^- \end{pmatrix},
\quad S =\frac{S_R+iS_I}{\sqrt2},
\end{equation}
where $w^+$ and $z$ give masses of $W^+$ and $Z$ gauge bosons in the SM via Higgs mechanism.
We denote the nonzero VEV of $\varphi$ to be $v'$.
Then, we define the mixing between $h'$ and $r$ to be
\begin{align}
& h'= c_\theta h -s_\theta H,
\quad 
 r= s_\theta h + c_\theta H,\\
%%%
&s_\theta \sim \frac{ \lambda_{H\varphi} v v_\varphi }{m_h^2-m_H^2}, %ここ適当！
\end{align}
where $h$ and $H$ are respectively the mass eigenvalues of  the SM Higgs and the second Higgs.
Moreover, each of $m_h$ and $m_H$ is mass eigenvalue for $h$ and $H$. 
\\
At the tree-level, $S$ and $\eta_0$ are recognized as complex bosons, since there are no mass differences between $\eta_R(\eta_I)$ and $S_R(S_I)$.
However these mass differences arise from a one-loop diagram as shown in Fig.~\ref{fig:lam5-1lp},
which is given by $a$ and $b$ terms in Eq.~(\ref{eq:lpy}). %the Yukawa Lagrangian.
The radiative correction for $S$ is given by
\begin{align}
\delta V_S\simeq \delta\mu_S^2 (S_R^2-S_I^2) ,\quad
\delta\mu_S^2=-\frac{2}{3} \frac{a^2}{(4\pi)^2} m^2_f,
\end{align}
where $m_f\equiv b v'/\sqrt2$.
Thus, the mixing angles for inert bosons are given by
\begin{align}
& S_R= c_R \chi_{R_1} +s_R  \chi_{R_2},
\quad 
 \eta_R= -s_R \chi_{R_1} + c_R  \chi_{R_2},\\
%%%
& S_I= c_I \chi_{I_1} +{s_I}  \chi_{I_2},
\quad 
 \eta_I = -s_I \chi_{I_1} + c_I  \chi_{I_2},\\
 &s_R^2 \simeq \frac12 \frac{\mu_0^2 v^2 }{(M^2_S - M_\eta^2)^2}
 \left( 1  -  \frac{4\delta\mu_S^2 }{M^2_S - M_\eta^2}\right),\\
 &s_I^2 \simeq \frac12 \frac{\mu_0^2 v^2 }{(M^2_S - M_\eta^2)^2}
 \left( 1  + \frac{4\delta\mu_S^2 }{M^2_S - M_\eta^2}\right), \\
%%%
&M^2_S = \mu_S^2+\frac12(\lambda_{HS}v^2+\lambda_{S\varphi} v'^2),\nn\\
&M^2_\eta = \mu_\eta^2+  \frac12\left(\lambda_{\eta\varphi} v'^2 +(\lambda_{H\eta} + \lambda'_{H\eta} )v^2\right).
 \end{align}
Since we assume to be $\delta\mu^2_S<<M^2_S,M^2_\eta$~\footnote{If the mass of $m_f$ is much larger than the boson masses, we need to impose these mass hierarchies among them as an assumption.
Otherwise, it would be reasonable since $\delta\mu^2_S$ is induced at one-loop level.}, we can simplify the mixing angles for $s_R$ and $s_I$ to be the same forms:
\begin{align}
 s_\beta^2 \equiv s_R^2 \sim s^2_I \sim \frac12 \frac{\mu_0^2 v^2 }{(M^2_S - M_\eta^2)^2} .
 \end{align}
Moreover, we assume to be $\mu_0 v <<M^2_S - M_\eta^2$.
In this case, we can simplify the mass eigenvalues to be
\begin{align}
(M^2_S\equiv )m^2_{\chi_1} =   m^2_{\chi_{R_1}} \sim  m^2_{\chi_{I_1}},\\
(M^2_\eta \equiv) m^2_{\chi_2} =  m^2_{\chi_{R_2}} \sim  m^2_{\chi_{I_2}}.
\end{align}
The mass eigenvalue of $\eta^\pm$ is given by
\begin{align}
m_{\eta_\pm} = \mu^2_\eta +\frac12 (\lambda_{H\eta} v^2 + \lambda_{\eta\varphi}v'^2).
\end{align}
In general, $m_{\eta_\pm} \neq m_{\chi_2}$, but we simply put $m_{\eta_\pm} = m_{\chi_2}$ in our analysis below. 
Throughout this paper, the mixing angles are fixed to be $s_\theta = s_\beta = 0.1$.
The angle $s_\beta$ has to be small so that $m_{\eta^\pm} \simeq m_{\chi_2}$ holds, and $s_\beta$ is taken to be the same as $s_\theta$ for simplicity.
This value of $s_\theta$ is a conservative choice, since it is below the upper bounds on the mixing angle between the SM Higgs and a singlet scalar for $200~{\rm GeV} \lesssim m_H \lesssim 1~{\rm TeV}$, where the most stringent bound is about 0.17 at $m_H = 1$ TeV~\cite{Robens:2015gla}. 
In our neutrino sector, we apply these simplified forms.

%%%%%%%%%%%%%%%%%%%
%%%%%%%%%%%%%%%%%%%

\subsection{Charged-lepton mass matrix}
The mass matrix of charged-lepton comes from the first term in Eq.(\ref{eq:lpy}) which is given by
\begin{align}
m_\ell = \frac{v_H}{\sqrt2}
 \left(\begin{array}{ccc} 
 a_0+2 a_1 y_1 & (-a_1+a_2) y_3 & -(a_1+a_2) y_2 \\
-(a_1+a_2) y_3 &2 a_1 y_2 & a_0+(-a_1+a_2) y_1 \\
  (-a_1+a_2) y_2 &a_0-(a_1+a_2) y_1 & 2 a_1 y_3  \end{array} \right),
  %%% 
\label{eq:cgd-lep}
\end{align}
where $v_H$ is vacuum expectation value (VEV) of $H$, and $\{a_0, a_1,a_2\}$ are real parameters without loss of generality.
$Y^{(0)}_{3}\equiv [y_1,y_2,y_3]^T$~\footnote{In details, see ref.~\cite{Qu:2024rns}.}
and $Y^{(0)}_1$ is involved in $a_0$.
The mass eigenvalues for the charged-leptons are simply obtained via diag.$(m_e,m_\mu,m_\tau)\equiv V_L^\dag m_\ell V_R$.
Therefore, $V_L^\dag m_\ell m^\dag_\ell V_L ={\rm diag.}(|m_e|^2,|m_\mu|^2,|m_\tau|^2)$.
%%%
$\{a_0, a_1,a_2\}$ are fixed to fit the three observed charged-lepton mass eigenvalues by the following relations:
\begin{align}
&{\rm Tr}[m_\ell m^\dag_\ell] = |m_e|^2 + |m_\mu|^2 + |m_\tau|^2,\quad
 {\rm Det}[m_\ell m^\dag_\ell] = |m_e|^2  |m_\mu|^2  |m_\tau|^2,\nn\\
&({\rm Tr}[m_\ell m^\dag_\ell])^2 -{\rm Tr}[(m_\ell m^\dag_\ell)^2] =2( |m_e|^2  |m_\mu|^2 + |m_\mu|^2  |m_\tau|^2+ |m_e|^2  |m_\tau|^2 ).\label{eq:l-cond}
\end{align}

\subsection{Neutral fermion mass matrix}
The mass matrix of $N_R$ is induced via the term $[M_N \overline{N_R^C} N_R]$ in Eq.~(\ref{eq:lpy}).
The concrete form is found as
\begin{align}
M_N&= M_3
\left[\begin{array}{ccc}
\tilde{M}_0+ 2y_{1}  & -y_{3}  & -y_{2}  \\ 
-y_{3} & 2y_{2} & \tilde{M}_0-y_{1} \\ 
-y_{2} & \tilde{M}_0-y_{1} &2 y_{3} \\ 
\end{array}\right],
%%%
\end{align}
where $\tilde{M}_0 \equiv M_0/M_3$ and $M_0$ includes $Y^{(0)}_1$.
These symmetric mass matrix is diagonalized by a unitary matrix $U_N$ as $D_N\equiv U_N^T M_N U_N$.
For our convenience to construct the active neutrino mass matrix, we define a dimensionless mass eigenvalues of $N_R$ which is denoted by $D_N/M_3 \equiv \tilde D_N\equiv U_N^T \tilde M_N U_N$. 
Furthermore, $\psi_R$ is the mass eigenstate for $N_R$ that appears below.

\subsection{Dirac interaction term}
The Dirac interaction terms $[Y^{(0)}_{1,3}\overline{ L_L} \eta N_R]$ give a specific matrix which is denoted by $y_\eta$.
Then, it is found as
\begin{align}
& y_\eta = 
 \left[\begin{array}{ccc}
y_d+ 2 y_{d_3} y_{1}  & -(y_{d_3}-y'_{d_3})y_{3}  & -(y_{d_3}+y'_{d_3})y_{2}  \\ 
-(y_{d_3}+y'_{d_3})y_{3} & 2 y_{d_3} y_{2} & y_d-(y_{d_3}-y'_{d_3})y_{1} \\ 
-(y_{d_3}-y'_{d_3})y_{2} & y_d -(y_{d_3}+y'_{d_3})y_{1} &2 y_{d_3} y_{3} \\ 
\end{array}\right]\equiv y_d \widetilde{y_\eta},
%%%
\end{align}
where $y_d$, which involves $Y^{(0)}_1$, is considered as an overall parameter, and  $y_{d_3},y'_{d_3}$ are complex free parameters.

\subsection{Neutrino mass matrix}
\label{subsect:neut}
%In this subsection, 
The mass matrix of active neutrino is generated via two-loop diagram and
its explicit form is given by
%{\color{red} 
\begin{align}
m_{\nu_{ij}} &\approx  -\frac{2M_3}{3(4\pi)^4} (a y_d s_\beta c_\beta)^2 \times
\left[m_f^2 \sum_{\alpha=1-3}
 \widetilde{Y_{\eta_{i\alpha}}} {\tilde D}_{N_\alpha} \widetilde{Y_{\eta_{\alpha j}}}^T F_{\nu_\alpha} \right]
 \nn\\
 &\equiv \kappa_\nu  \widetilde {m_{\nu_{ij}}},\\
 %%% %%%
 F_{\nu_\alpha} &\equiv 
 \left[
 G^a(m_{\chi_1})+G^a(m_{\chi_2})+2 H^a(m_{\chi_1},m_{\chi_2})
 \right],\\
 %%%
 G^a(m)&\approx \frac{D_{N_a}^2 -m^2-D_{N_a}^2\ln\frac{D_{N_a}^2}{m^2}}{(D_{N_a}^2-m^2)^2},\\
 H^a(m_1,m_2)&\approx \frac{1}{m^2_1-m_2^2}
 \left[
 \frac{m^2_1}{m^2_1-D_{N_a}^2} \ln\frac{m^2_1}{D_{N_a}^2}-\frac{m^2_2}{m^2_2-D_{N_a}^2} \ln\frac{m^2_2}{D_{N_a}^2}
 \right]
 ,
\end{align}
where $\widetilde{Y_\eta} = \widetilde{y_\eta} U_N$, $\kappa_\nu\equiv -\frac{2M_3}{3(4\pi)^4} (a y_d s_\beta c_\beta)^2$, and $ \widetilde {m_{\nu_{ij}}}$ is rescaled neutrino mass matrix. 
$m_f$ is the mass of $f$ that is given by $b v'/\sqrt2$ after spontaneous symmetry breaking of $\varphi$.
%%%
Once we redefine the dimensionless neutrino mass matrix $\widetilde m_\nu\equiv m_\nu/\kappa_\nu$, 
$\widetilde m_\nu$ is diagonalized by a unitary matrix $V_\nu$ as
$\widetilde D_\nu \equiv V_\nu^\dag\widetilde m_\nu V_\nu^*$.
 Here $\widetilde D_\nu$ is denoted by $[\widetilde D_{\nu_1}, \widetilde D_{\nu_2}, \widetilde D_{\nu_3}]^T$. 
$ \kappa_\nu$ is determined by the following way:
\begin{align}
{\rm(NH):} \kappa_\nu^2 = \frac{\Delta m_{\rm atm}^2}{\widetilde{D}_{\nu_3}^2 - \widetilde{D}_{\nu_1}^2}, \quad
{\rm(IH):} \kappa_\nu^2 = \frac{\Delta m_{\rm atm}^2}{\widetilde{D}_{\nu_2}^2 - \widetilde{D}_{\nu_3}^2}, \quad
\end{align}
where $\Delta m_{\rm atm}^2$ is atmospheric neutrino mass square difference that is observable~\cite{Esteban:2020cvm}.
 NH and IH are respectively abbreviation of the normal and  inverted hierarchy.
Then, the solar neutrino mass square difference is given by
\begin{align}
\Delta m_{\rm sol}^2= {\kappa_\nu^2}({\widetilde D_{\nu_2}^2-\widetilde D_{\nu_1}^2}),
 \end{align}
 which can be compared with experimental value in NuFit 6.1~\cite{Esteban:2024eli}. 
The observed mixing matrix $U$ is defined as $U\equiv V_L^\dag V_\nu$ and it is written by the following form:
\begin{align}
%U_{\rm PMNS}= 
\begin{pmatrix} c_{12} c_{13} & s_{12} c_{13} & s_{13} e^{-i \delta_{CP}} \\ 
-s_{12} c_{23} - c_{12} s_{23} s_{13} e^{i \delta_{CP}} & c_{12} c_{23} - s_{12} s_{23} s_{13} e^{i \delta_{CP}} & s_{23} c_{13} \\
s_{12} s_{23} - c_{12} c_{23} s_{13} e^{i \delta_{CP}} & -c_{12} s_{23} - s_{12} c_{23} s_{13} e^{i \delta_{CP}} & c_{23} c_{13} 
\end{pmatrix}
\begin{pmatrix} 1 & 0 & 0 \\ 0 & e^{i \frac{\alpha_{21}}{2}} & 0 \\ 0 & 0 & e^{i \frac{\alpha_{31}}{2}} \end{pmatrix},
\end{align}
where $c_{ij}$ and $s_{ij}$ stands for $\cos \theta_{ij}$ and $\sin \theta_{ij}$ respectively. 

Three mixing angles are then  found in terms of the component of $U$ as follows:
\begin{align}
& s^2_{13}=|U_{13}|^2, \quad
s^2_{23}=\frac{|U_{23}|^2}{1-|U_{13}|^2}, \quad
 s^2_{12}=\frac{|U_{12}|^2}{1-|U_{13}|^2},
\end{align}
where $s_{ij}(c_{ij})$ stands for $\sin \theta_{ij} (\cos \theta_{ij})$.

The sum of active neutrino masses, 
\[\kappa_\nu \left( \widetilde D_{\nu_1}  +\widetilde D_{\nu_2}  +\widetilde D_{\nu_3} \right),\]
 is one of the key observables that connects neutrino physics with cosmology and low-energy experiments. In the standard $\Lambda$CDM framework, massive neutrinos behave as hot dark matter and suppress the growth of cosmic structure at small scales through free-streaming. Combining the Planck CMB data with baryon acoustic oscillation (BAO) measurements yields a stringent upper bound of $\sum m_\nu < 0.12$~eV at 95\% confidence level~\cite{RoyChoudhury:2019hls}. Recent analyses incorporating the DESI 2024 BAO data have further pushed this limit down to $\sum m_\nu \lesssim 0.072$--$0.12$~eV~\cite{Allali:2024aiv, DESI:2024mwx}, which is already approaching the minimum value required by neutrino oscillation experiments in the NH, $\sum m_\nu \gtrsim 0.06$~eV. This has triggered active discussions on the possible tension between cosmological bounds and terrestrial oscillation data, and on the implications for the neutrino mass ordering.

It should be emphasized, however, that the above cosmological bound relies on the assumption that neutrinos free-stream without any non-standard interactions throughout the cosmic history. When neutrinos possess additional interactions with other light species, in particular with dark matter, their free-streaming nature is modified during the epoch of structure formation, and the corresponding suppression of the matter power spectrum is reduced. Recent systematic studies have shown that such non-standard neutrino interactions can relax the cosmological upper bound on $\sum m_\nu$ up to $\sim 0.15$--$0.20$~eV, depending on the strength and structure of the interaction~\cite{RoyChoudhury:2018gay, Shao:2024mag}. Therefore, the interpretation of the cosmological neutrino mass bound is in general model-dependent, and a careful assessment is required when confronting a specific model with the data.
%%%
%%
%

The effective mass for the neutrinoless double beta  is given by
\begin{align}
\langle m_{ee}\rangle =\kappa_\nu
\left| \widetilde D_{\nu_1} c^2_{12} c^2_{13}+\widetilde D_{\nu_2} s^2_{12} c^2_{13}e^{i\alpha_{21}}
+\widetilde D_{\nu_3} s^2_{13}e^{i(\alpha_{31}-2\delta_{CP})} \right|,
\end{align}
that would be tested by experiments such as  KamLAND-Zen data measured in future~\cite{KamLAND-Zen:2024eml}.
The current  upper bound is found as $\langle m_{ee}\rangle<(28-122)$ meV at 90 \% confidence level.
% and we will use this bound in our numerical analysis later.
%
As a more reliable measurement than sum of the neutrino masses, there is direct search for neutrino mass by the Karlsruhe Tritium Neutrino (KATRIN) experiment~\cite{KATRIN:2024cdt}
%that is the first sub-eV sensitivity on 
%$m_{\nu_e}^2=(0.26\pm0.34)$ eV$^2$ 
$m_{\nu_e}< 0.45$ eV at 90 \% CL. Here, $m_{\nu_e}^2\equiv \sum_i|U_{1i}|^2 D^2_{\nu_i}$.
We note that the best-fit value in the latest KATRIN analysis is marginally negative, $(m^2_{\nu_e}=-0.14_{-0.15}^{+0.13}$ eV$^2$).
 This naturally arises from statistical fluctuations around a true mass that is well below the current experimental sensitivity.
 The collaboration appropriately accounts for this effect to derive a robust and unbiased upper limit.
However since our predicted value is far below the experimental upper bound, and 
we do not consider this observable in a numerical analysis.

\subsection{ Charged lepton flavor violations (cLFVs) and lepton anomalous magnetic dipole moment }
cLFV are induced through Yukawa interactions related to  $y_\eta$ at one-loop level
 and its branching formulae(BRs) are given by~\cite{Lindner:2016bgg, Baek:2016kud}
\begin{align}
{\rm BR}(\ell_i\to\ell_j\gamma) 
&\approx
|y_d|^4C_{ij}\frac{48\pi^3\alpha_{em}}{G_F^2 (4\pi)^4}
\left|\sum_{\alpha=1-3}\widetilde{Y'_{\eta_{j\alpha}}} \widetilde{Y'^\dag_{\eta_{\alpha i}}} F(D_{N_\alpha},m_{\eta^\pm})\right|^2\nn\\
&\equiv 
|y_d|^4 \widetilde{{\rm BR}}(\ell_i\to\ell_j\gamma) ,
%\nonumber \\ & =
% \left|\frac{\kappa_\nu}{M_3}\right|^2 \frac{C_{ij}}{|a|^4}
% \frac{48\pi^3\alpha_{em}C_{ij}}{G_F^2 (4\pi)^4}
%\left|\sum_{\alpha=1-3}Y'_{\eta_{j\alpha}} Y'^\dag_{\eta_{\alpha i}} F(D_{N_\alpha},m_{\eta^\pm})\right|^2,
\end{align}
and
\begin{align}
&F(m_a,m_b) \approx \frac{2 m^6_a+3m^4_am^2_b-6m^2_am^4_b+m^6_b+12m^4_am^2_b\ln\left(\frac{m_b}{m_a}\right)}{12(m^2_a-m^2_b)^4},
\end{align}
where $\widetilde{Y'_\eta} \equiv V_L^\dag \widetilde{Y_\eta}$, $C_{21}=1$, $C_{31}=0.1784$, $C_{32}=0.1736$, $\alpha_{em}(m_Z)\approx1/137$, and $G_F=1.166\times10^{-5}$ GeV$^{-2}$.
Currently experimental upper bounds of the BRs are given 
by~\cite{MEGII:2025gzr, MEGII:2023ltw, BaBar:2009hkt, Belle:2021ysv}
\label{eq:lfvs-cond}
\begin{align}
& {\rm BR}(\mu\to e\gamma)\lesssim 1.5\times10^{-13}, \
 {\rm BR}(\tau\to e\gamma)\lesssim 3.3\times10^{-8}, \
 {\rm BR}(\tau\to\mu\gamma)\lesssim 4.4\times10^{-8}.
\end{align}
{\color{red}
\if0
In our 
Inert charged scalar boson mass is also constrained from collider search since it could be produced via electroweak process if it is light enough. We adopt the constraints by LEP
experiment~\cite{ALEPH:2013htx} as $m_{\eta^\pm} \gtrsim 100$ GeV in numerical analysis?
\fi
}

Electron magnetic dipole moment is given by
\begin{align}
\Delta a_\ell
&\approx |y_d|^2 \frac{m^2_\ell}{(4\pi)^2}
\left(\sum_{\alpha=1-3}\widetilde{Y'_{\eta_{\ell\alpha}}} \widetilde{Y'^\dag_{\eta_{\alpha \ell}}} F(D_{N_\alpha},m_{\eta^\pm})\right)
\nn\\&\equiv 
|y_d|^2 \widetilde{\Delta a_\ell}.
\end{align}
The lepton $g-2$ receives the following experimental measurements~\cite{Fan:2022oyb,Fan:2022eto,ParticleDataGroup:2024cfk,Morel:2020dww}:
\begin{align}
\Delta a_e = (3.41 \pm 1.64) \times 10^{-13} \, , \quad \Delta a_{\mu} = (39 \pm 64) \times 10^{-11} \, .
\label{eq:g-2ell}
\end{align}
Here, $\Delta a_{\tau}$ is less precise compared with $\Delta a_{e, \mu}$, and therefore, we neglect our prediction for $\Delta a_{\tau}$ in the numerical analysis. 
In fact, since there is no specific mechanism to enhance $\Delta a_{\tau}$, its prediction is easily estimated via naive minimal flavor violation relation, $\Delta a_{\tau} / \Delta a_{\ell} \simeq ( m_{\tau} / m_{\ell} )^2$ for $\ell = e, \mu$.

It is worthwhile mentioning that the stringent bound arises from BR$(\mu\to e\gamma)$ specifically on flavor symmetric models.
In fact, the upper bound sometimes conflicts the relic density of $N_R$ DM, since its main term comes from the same Yukawa couplings as the $\mu\to e\gamma$.
Thus, it is useful to estimate the maximum value on $|y_d|$ that satisfies this constraint, and its formula is simply given by
\begin{align}
|y_d|_{\rm max} = \left(\frac{1.5\times10^{-13}}{\widetilde{{\rm BR}}(\mu\to e\gamma) }\right)^{1/4}\lesssim 4\pi,
\end{align}
where the left side of inequality is a perturbative limit. Accordingly, we need to satisfy $|y_{d_3}|, |y'_{d_3}|\lesssim4\pi$.
In a numerical analysis, calculation of the DM relic density has to satisfy this condition.

\section{ Dark matter}\label{sec:dm}
Here, we assume our DM be fermionic ones; $\psi_{R_1}$ or  $f$
where $\psi_R$ is the mass eigenstate of $N_R$.
The DM is $\psi_{R_1}$ when $D_{N_1} < m_f, m_\eta, m_S$, and it is $f$ when $m_f < D_{N_1}, m_\eta, m_S$.
 
The relic density of DM is determined by the Planck observation~\cite{Planck:2018vyg} as
\begin{align}
\Omega_{\rm DM} h^2 = 0.120 \pm 0.001 ,
\label{eq:relic-obs}
\end{align}
where $h$ is the Hubble constant in units of 100 km/s/Mpc, $h = 0.674 \pm 0.005$~\cite{Planck:2018vyg}.
We assume that the DM candidates in our model are thermally produced and their relic density is determined by the freeze-out.
The relic density is roughly inversely proportional to the thermally averaged annihilation cross section times the relative velocity, $\langle \sigma v \rangle$, at the freeze-out.
Thus, $\langle \sigma v \rangle$ at the freeze-out has to take an appropriate value to satisfy Eq.~(\ref{eq:relic-obs}).
In our numerical analysis, we compute the relic density by \texttt{micrOMEGAs} 6.2.3~\cite{Alguero:2023zol}.
In the following, we discuss the dominant annihilation processes for each DM candidate.
 
\subsection{$X_R\equiv \psi_{R_1}$ DM case}
The relevant Lagrangian to obtain the relic density of DM is given by
\begin{align}
y_d {\bar \nu}_{L_i} \widetilde{Y_{\eta_{i1}}} X_R (-s_\beta \chi_1 + c_\beta \chi_2) +
y_d {\bar\ell}_{L_i} \widetilde{Y'_{\eta_{i1}}} X_R \eta^- 
+ {\rm h.c.} . 
\end{align}
 
\subsubsection*{$X_R$ DM in NH}
 
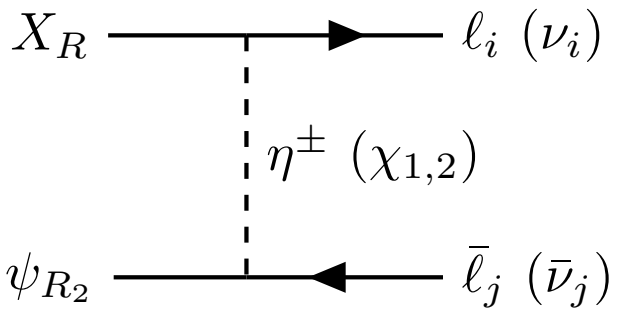
\begin{figure}[tb]
\begin{center}
\begin{tikzpicture}
\begin{feynman}[large]
\vertex (i1) {\(X_R\)};
\vertex [below=1.6cm of i1] (i2) {\(\psi_{R_2}\)};
\vertex [right=1.3cm of i1] (v1);
\vertex [right=1.3cm of i2] (v2);
\vertex [right=1.3cm of v1] (o1) {\(\ell_i\ (\nu_i)\)};
\vertex [right=1.3cm of v2] (o2) {\(\bar\ell_j\ (\bar\nu_j)\)};
\diagram* {
(i1) -- [plain] (v1) -- [fermion] (o1),
(i2) -- [plain] (v2) -- [anti fermion] (o2),
(v1) -- [scalar, edge label={\(\eta^\pm\ (\chi_{1,2})\)}] (v2),
};
\end{feynman}
\end{tikzpicture}
\end{center}
\vspace{-0.7cm}
\caption{Coannihilation of $X_R$ with $\psi_{R_2}$ into $\ell_i\bar\ell_j$ ($\nu_i\bar\nu_j$) via the $t$-channel exchange of $\eta^\pm$ ($\chi_{1,2}$).
The $u$-channel diagram is obtained by exchanging the two initial fermions.}
\label{fig:coann-X}
\end{figure}
 
In the $X_R$ DM case, the coannihilation of $X_R$ with $\psi_{R_2}$ is important to reproduce the observed relic density, where $\psi_{R_2}$ is the second lightest mass eigenstate of $N_R$.
The self-annihilation of $X_R$ into a pair of leptons occurs via the $t$- and $u$-channel exchange of $\eta^\pm$ and $\chi_{1,2}$.
The initial state of the two $X_R$ in the $s$-wave has the total angular momentum zero because $X_R$ is a Majorana fermion.
Thus, the $s$-wave requires a helicity flip of the final state leptons and is suppressed by their masses.
On the other hand, if the $\psi_{R_2}$ mass ($D_{N_2}$) is close to $m_X$ (the mass of $X_R$), the coannihilation $X_R \psi_{R_2} \to \ell_i \bar{\ell}_j$ ($\nu_i \bar{\nu}_j$) shown in Fig.~\ref{fig:coann-X} contributes to the effective annihilation cross section~\cite{Griest:1990kh}.
The interactions of $\psi_{R_2}$ are obtained by replacing $X_R$, $\widetilde{Y_{\eta_{i1}}}$, and $\widetilde{Y'_{\eta_{i1}}}$ in the above Lagrangian with $\psi_{R_2}$, $\widetilde{Y_{\eta_{i2}}}$, and $\widetilde{Y'_{\eta_{i2}}}$, respectively.
 
\begin{table}[tb]
 \centering
 \begin{tabular}{c|c|c|c|c|c}
 \hline
    & $m_X$ [GeV] & $D_{N_2}$ [GeV] & $m_{\eta^\pm}$ [GeV] & $|y_d|$ & $\Omega_{\mathrm{DM}}h^2$ \\
 \hline
 NH & ${296.02}$ & ${296.07}$ & ${3491.2}$ & ${1.4298}$ & ${0.1204}$ \\
 \hline
 IH & ${32.344}$ & ${34.149}$ & ${55013}$ & ${1.2675}$ & ${0.1203}$ \\
 \hline
 \end{tabular}
 \caption{
 The $X_R$ DM case: benchmark points that reproduce the observed relic density within $1\sigma$ for NH and IH.}
 \label{tab:benchmark-X}
\end{table}
 
Table~\ref{tab:benchmark-X} summarizes the benchmark points for the NH and IH, in which the masses of $X_R$, $\psi_{R_2}$, and $\eta^\pm$, the Yukawa coupling $|y_d|$, and the resulting relic density are listed.
In the NH, the benchmark point reproduces the observed relic density within $1\sigma$ of Eq.~(\ref{eq:relic-obs}) with $|y_d| \simeq 1.4$, and this value of $|y_d|$ is consistent with the constraints of the lepton sector including ${\rm BR}(\mu\to e\gamma)$, as shown later in Table~\ref{sample_nh}.
Among the processes that determine this relic density, the coannihilation $X_R \psi_{R_2} \to \tau \bar{\tau}$ via the $t$-channel exchange of $\eta^\pm$ shown in Fig.~\ref{fig:coann-X} gives the largest contribution.
The dominant final state, however, depends on the parameter point, and the coannihilation into neutrinos, $X_R \psi_{R_2} \to \nu_\tau \bar{\nu}_\tau$, can be dominant for other parameter choices.
 
\subsubsection*{$X_R$ DM in IH}
 
In the IH, the observed relic density is also reproduced by the coannihilation of $X_R$ with $\psi_{R_2}$, as in the NH.
The benchmark point for the IH, listed in the second row of Table~\ref{tab:benchmark-X}, gives the relic density within $1\sigma$ of Eq.~(\ref{eq:relic-obs}) with $|y_d| \simeq 1.3$, and this value of $|y_d|$ is also consistent with the constraints of the lepton sector, as shown later in Table~\ref{sample_ih}.
Unlike the benchmark point for the NH, the relic density at this point is determined mostly by the coannihilation into neutrinos, $X_R \psi_{R_2} \to \nu_\mu \bar{\nu}_\mu$.
This is because $\eta^\pm$ and $\chi_2$ are as heavy as about 55 TeV at this point, so that the coannihilation proceeds mainly through the $t$-channel exchange of the lighter $\chi_1$ with a mass of about 69 GeV, which couples only to the neutrinos among the leptons.
 
\subsubsection*{Direct and indirect detection}
 
Next, the constraints from direct detection are considered.
The DM $X_R$ does not interact with quarks at tree level, since it couples to the SM leptons and the inert bosons only.
The scattering of $X_R$ off nuclei arises at one-loop level via $\eta^\pm$ and $\chi_{1,2}$, and its rate is expected to be strongly suppressed.
 
Finally, let us comment on indirect detection.
At present, $\psi_{R_2}$ has already decayed into $X_R$, and the annihilation of DM in our Galaxy proceeds only through the self-annihilation of $X_R$.
The self-annihilation is $p$-wave, and $\sigma v_{\rm rel}$ is proportional to $v_{\rm rel}^2$.
Since the relative velocity of DM is $v_{\rm rel} \sim 10^{-3}$, the annihilation cross section at present is small enough to satisfy the constraints from indirect detection such as gamma-ray observations of dwarf spheroidal galaxies and CMB.

\subsection{$f$ DM case}
The relevant Lagrangian to obtain the relic density of DM is given by
\begin{align}
{\overline f^C_L} f_L (s_\theta h + c_\theta H) + \frac{m_{f_{SM}} }{v} \bar f_{SM} f_{SM} (c_\theta h - s_\theta H)
+ {\rm h.c.}.
\label{eq:lag-f}
\end{align}
 
\subsubsection*{$f$ DM in NH}
 
\begin{figure}[tb]
\begin{center}
\begin{tikzpicture}
\begin{feynman}[large]
\vertex (i1) {\(f\)};
\vertex [below=1.6cm of i1] (i2) {\(f\)};
\vertex [right=1.3cm of i1] (v1);
\vertex [right=1.3cm of i2] (v2);
\vertex [right=1.3cm of v1] (o1) {\(h\ (H)\)};
\vertex [right=1.3cm of v2] (o2) {\(h\ (H)\)};
\diagram* {
(i1) -- [plain] (v1) -- [scalar] (o1),
(i2) -- [plain] (v2) -- [scalar] (o2),
(v1) -- [plain, edge label=\(f\)] (v2),
};
\end{feynman}
\end{tikzpicture}
\hspace{1.5cm}
\begin{tikzpicture}
\begin{feynman}[large]
\vertex (i1) {\(f\)};
\vertex [below=2.0cm of i1] (i2) {\(f\)};
\vertex [below right=1.0cm and 1.3cm of i1] (v1);
\vertex [right=1.6cm of v1] (v2);
\vertex [above right=1.0cm and 1.3cm of v2] (o1) {\(h\)};
\vertex [below right=1.0cm and 1.3cm of v2] (o2) {\(h\)};
\diagram* {
(i1) -- [plain] (v1),
(i2) -- [plain] (v1),
(v1) -- [scalar, edge label=\(h\)] (v2),
(v2) -- [scalar] (o1),
(v2) -- [scalar] (o2),
};
\end{feynman}
\end{tikzpicture}
\end{center}
\vspace{-0.7cm}
\caption{Annihilation of $f$ into $hh$, $hH$, and $HH$ via the $t$-channel exchange of $f$ (left), and into $hh$ via the $s$-channel exchange of $h$ (right).
The $u$-channel diagram is obtained by exchanging the two final scalars.}
\label{fig:ann-f}
\end{figure}
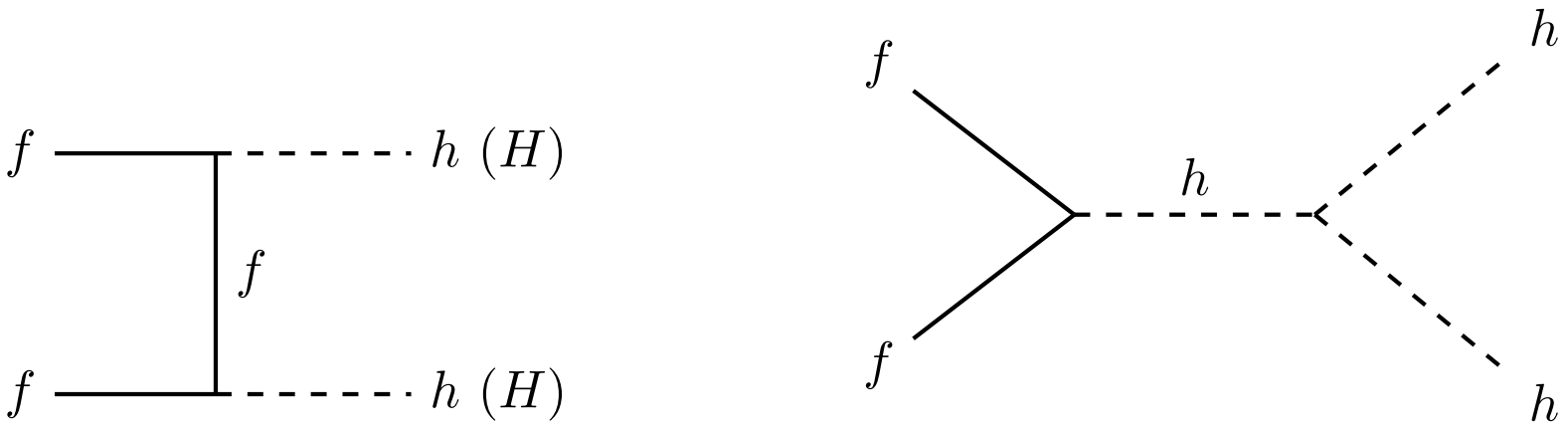
 
In the $f$ DM case, the annihilation of $f$ into $hh$, $hH$, and $HH$ is important to reproduce the observed relic density.
These processes occur via the $t$- and $u$-channel exchange of $f$ through the couplings of $f$ to $h$ and $H$ in Eq.~(\ref{eq:lag-f}), as shown in Fig.~\ref{fig:ann-f}.
In $f f \to hh$, the $s$-channel exchange of $h$ also contributes.
On the other hand, the annihilation into a pair of the SM fermions via the $s$-channel exchange of $h$ and $H$ is suppressed by the small Yukawa couplings of the SM fermions, except near the resonance of $h$ at $m_f \simeq m_h/2$.
 
\begin{table}[tb]
 \centering
 \begin{tabular}{c|c|c|c|c}
 \hline
    & $m_f$ [GeV] & $m_H$ [GeV] & $|b|$ & $\Omega_{\mathrm{DM}}h^2$ \\
 \hline
 NH & ${588.41}$ & ${1000}$ & ${1.8290}$ & ${0.1208}$ \\
 \hline
 IH & ${182.01}$ & ${3000}$ & ${4.0878}$ & ${0.1207}$ \\
 \hline
 \end{tabular}
 \caption{
 The $f$ DM case: benchmark points that reproduce the observed relic density within $1\sigma$ for NH and IH.}
 \label{tab:benchmark-f}
\end{table}
 
The first row of Table~\ref{tab:benchmark-f} shows a benchmark point for the NH that reproduces the observed relic density.
For this point, the DM mass $m_f$, the mass of $H$, the Yukawa coupling $|b|$, and the relic density $\Omega_{\rm DM}h^2$ are listed.
The relic density at this point is within $1\sigma$ of Eq.~(\ref{eq:relic-obs}).
For this benchmark point, the dominant process is $f f \to hH$, which is kinematically allowed because $2 m_f > m_h + m_H$.
Among all the parameter points that reproduce the observed relic density in the NH, however, $f f \to hh$ is the main process at most of the points.
The processes $f f \to hH$ and $f f \to HH$ become dominant for heavier $f$, and $f f \to b\bar{b}$ gives the largest contribution near the resonance of $h$ at $m_f \simeq m_h/2$.
 
\subsubsection*{$f$ DM in IH}
 
In the IH, the observed relic density is also reproduced by the annihilation of $f$ into $h$ and $H$, as in the NH, and the dominant final state depends on the mass of $f$.
At most of the parameter points, $f f \to hh$ is the main process, while $f f \to hH$ and $f f \to HH$ become dominant only for heavier $f$, which kinematically requires $2m_f > m_h + m_H$ and $m_f > m_H$, respectively.
The benchmark point for the IH, listed in the second row of Table~\ref{tab:benchmark-f}, reproduces the relic density within $1\sigma$ of Eq.~(\ref{eq:relic-obs}) with $m_f \simeq 182$ GeV and $m_H = 3000$ GeV.
This point also satisfies the constraints of the lepton sector, as shown later in Table~\ref{sample_ih}.
At this point, $f f \to hh$ is the main process, because $f f \to hH$ and $f f \to HH$ are kinematically forbidden.
A heavier solution with $m_f \simeq 10$ TeV, where $f f \to HH$ is dominant, is also found, and its viability as the DM is discussed below.
 
\subsubsection*{Direct and indirect detection}
 
Next, the constraints from direct detection are considered.
Unlike the $X_R$ DM case, the DM $f$ interacts with quarks at tree level, since both $h$ and $H$ couple to $f$ and the SM fermions in Eq.~(\ref{eq:lag-f}).
The scattering of $f$ off nuclei occurs via the $t$-channel exchange of $h$ and $H$.
The exchange of $h$ gives the dominant contribution, because the contribution of $H$ is suppressed by $m_h^2/m_H^2$.
For the benchmark points in Table~\ref{tab:benchmark-f}, the spin-independent cross section of this scattering exceeds the upper bound given by the LZ experiment~\cite{LZ:2024zvo}.
Therefore, the DM $f$ at these points is excluded by direct detection.
 
To evade this constraint, $s_\theta$ has to be much smaller than 0.1.
The observed relic density can then be reproduced by $f f \to HH$ through the coupling proportional to $c_\theta$ in Eq.~(\ref{eq:lag-f}), but this process occurs only for a heavy $f$ with $m_H < m_f$, as in the solution with $m_f \simeq 10$ TeV in the IH.
However, $f$ is the DM only when it is lighter than the other DM candidates in this model, such as $X_R$ and the neutral inert bosons $\chi_{1,2}$, which is difficult to realize for such a heavy $f$.
The resonant annihilation through the $s$-channel exchange of $h$ at $m_f \simeq m_h/2$ may provide another possibility, although it requires $m_f$ to be close to $m_h/2$.
Therefore, $X_R$ is a more promising candidate than $f$ for thermally produced DM in this model, while the $f$ DM may still be viable if it is produced non-thermally.
 
Finally, let us comment on indirect detection.
The initial state of the two $f$ in the $s$-wave is CP-odd because $f$ is a Majorana fermion, while the final state of the two CP-even scalars with the total angular momentum zero is CP-even.
Thus, the annihilation of $f$ into $hh$, $hH$, and $HH$ is $p$-wave, and $\sigma v_{\rm rel}$ is proportional to $v_{\rm rel}^2$.
As in the $X_R$ DM case, the annihilation cross section at present is small enough to satisfy the constraints from indirect detection.

\section{Numerical analysis and phenomenology}
\label{sec:num}
In this section, we carry out a numerical analysis to fit the neutrino data and find some predictions of the model.
Here, we adopt Nufit 6.1~\cite{Esteban:2024eli} with five reliable experimental observables; three mixing angles ($s_{12},\ s_{13},\ s_{23}$), two mass squared differences ($\Delta m^2_{\mathrm{atm}},\ \Delta m^2_{\mathrm{sol}}$),
 while Dirac CP phase is regarded as an output parameter.
%In our analytical convenience which is discussed in the neutrino mass matrix of Sect.~\ref{subsect:neut}, we simply fix the best fit value for $\Delta m^2_{\mathrm{atm}}$.
Then, we accept the solutions up to 3$\sigma$ confidential level($\sim$99.73\%) that corresponds to $\chi^2\simeq18.21$.
We randomly select our input parameters within the following ranges 
\begin{align}
&   [\tilde M_0,\ |\tilde y_{d_3}|,\ |\tilde{y}'_{d_3}|] \in [10^{-5},10^{5}],
\quad
[m_f,\ M_3] \in [10^{-1},10^{7}] {\rm GeV}, 
\\
&  \quad [m_\eta,m_S]\in [ {\rm Min}(m_f,D_{N_1}),10^5]{\rm GeV}
,\quad \label{eq:inpara}
\end{align}
where $\tilde y_{d_3}^{(')}\equiv  y_{d_3}^{(')}/y_d$,
we work on whole the fundamental region of $\tau$,
and $\cal O$(100) GeV$\le m_\eta$ has to be satisfied via the LEP experiment. 
${\rm Min}[m_f,D_{N_1}]$ suggests that  the DM candidate is fermionic only; $f$ or $\psi_{R_1}$. 
%Before discussing the chi square analysis, it would be worthwhile for commenting on DM. Even though we randomly select our free input parameters in Eq.~(\ref{eq:inpara}), we implicitly consider  our DM candidate to be only fermions, therefore, Eq.~(\ref{eq:inpara}) is imposed.
%
Through our analysis, our plots are colored in terms of $\sum D_\nu$ by blue circles with $\sum D_\nu\le72$ meV, 
green circles with 72 meV $<\sum D_\nu\le120$ meV, and magenta triangles with  120 meV $<\sum D_\nu\le200$ meV.
In addition, we mark a cyan(black) {\it star} mark as a BP that satisfy the relic density at 1(3) $\sigma$ interval in case of $X_R$ DM candidate,
and a cyan(black) {\it cross} mark as a BP that satisfy the relic density at 1(3) $\sigma$ interval in case of $f$ DM candidate

\subsection{NH}

 %%%%%%%%%%%%%%%%%%%
\begin{figure}[tb]
\begin{center}
\includegraphics[width=88.0mm]{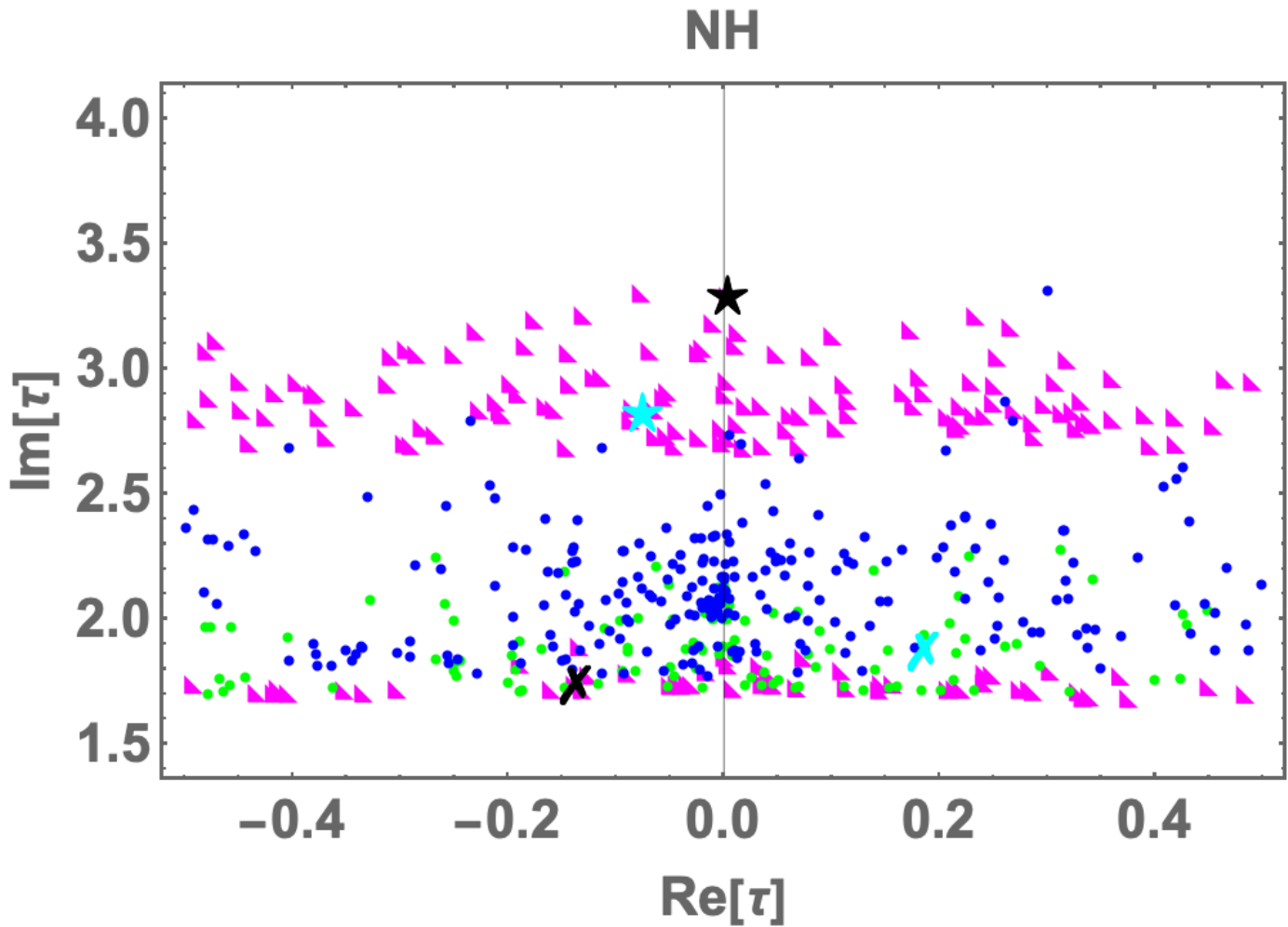}
%%%
\caption{Allowed regions of $\tau$ within the fundamental region. }
  \label{fig:taus}
\end{center}\end{figure}
%%%%%%%%%%%%%%%%%%%   
%
In Fig.~\ref{fig:taus}, we figure out the allowed range of $\tau$ in cases of NH.
Re[$\tau$] runs over all the fundamental region, while Im[$\tau$] is restricted by the range of [1.7-3.3].
Moreover, Im[$\tau$] is localized by [1.7-1.8] and [2.2-3.3] in case of 120 meV$\le\sum D_\nu\le$ 200 meV.
On the other hand, the Im[$\tau]\lesssim$ 3 is favored if $\sum D_\nu\le$ 120 meV.

 %%%%%%%%%%%%%%%%%%%
\begin{figure}[tb]
\begin{center}
\includegraphics[width=88.0mm]{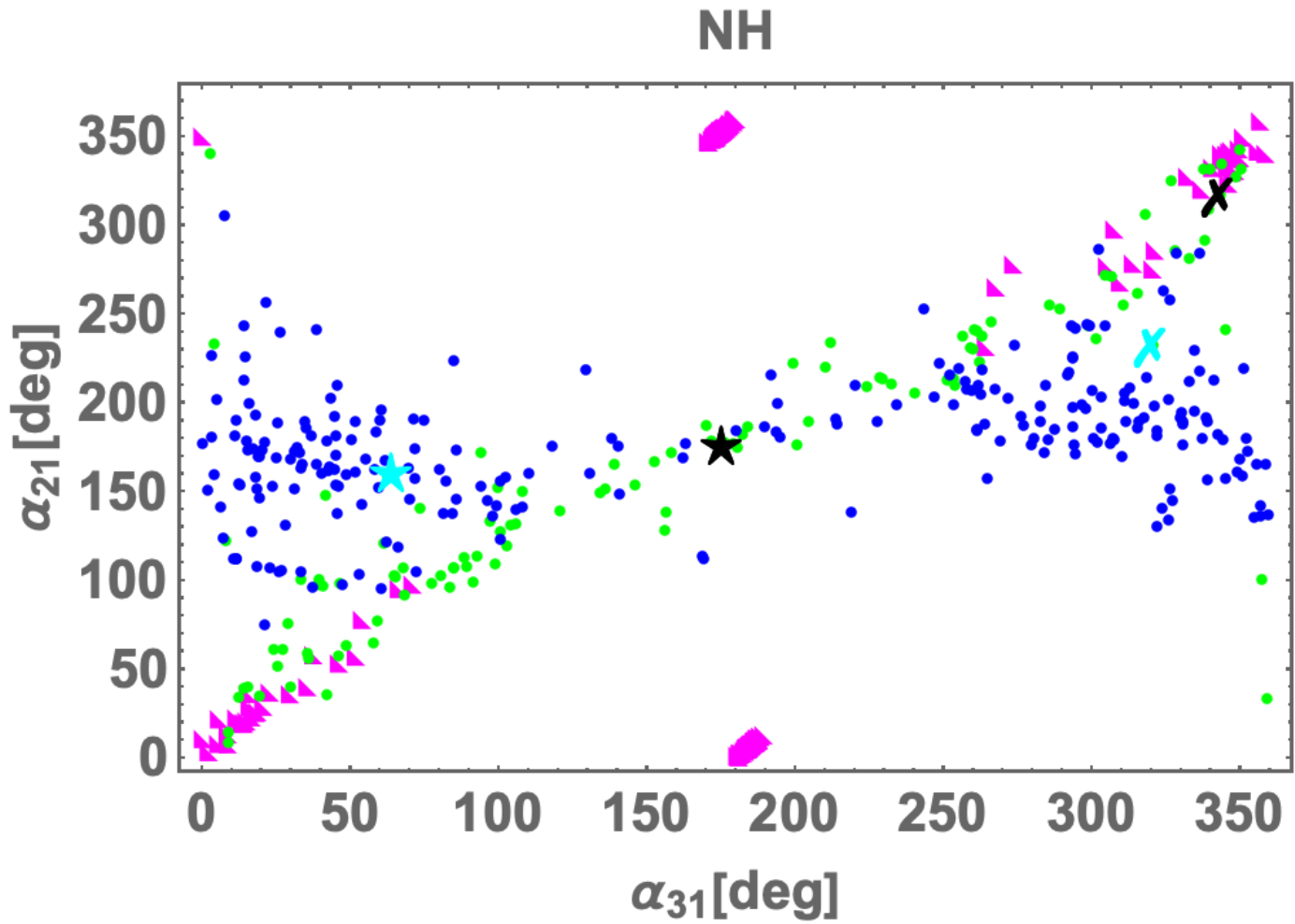}  
%%%
 \caption{Allowed regions of two Majorana phases in case of NH.
%where the figure arrangement and all legends are the same as the ones of Fig.~\ref{fig:taus}.
}
  \label{fig:majos}
\end{center}\end{figure}
%%%%%%%%%%%%%%%%%%%   
%%%%%%
In Fig.~\ref{fig:majos}, we figure out the allowed range of two Majorana phases in case of NH.
%where the figure arrangement and all legends are the same as the ones of Fig.~\ref{fig:taus}.
%
Although these two phases run whole the ranges, there are clearly some correlations between them.
Specifically, these phases are localized at nearby $[\alpha_{21},\alpha_{31}]=[0^\circ, 180^\circ]$ when 120 meV $<\sum D_\nu\le$ 200 meV.

 %%%%%%%%%%%%%%%%%%%
\begin{figure}[tb]
\begin{center}
\includegraphics[width=50.0mm]{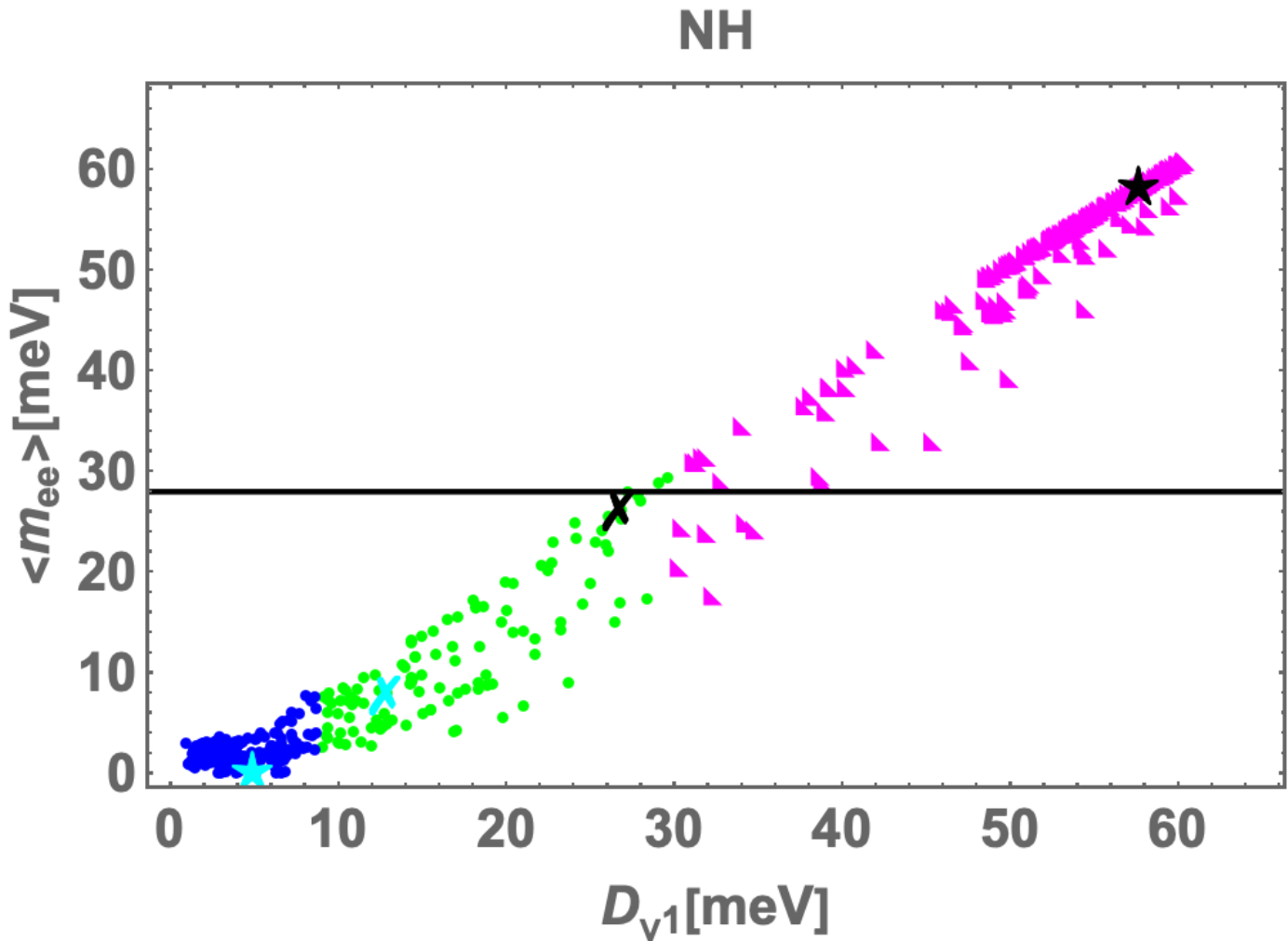} \quad
\includegraphics[width=50.0mm]{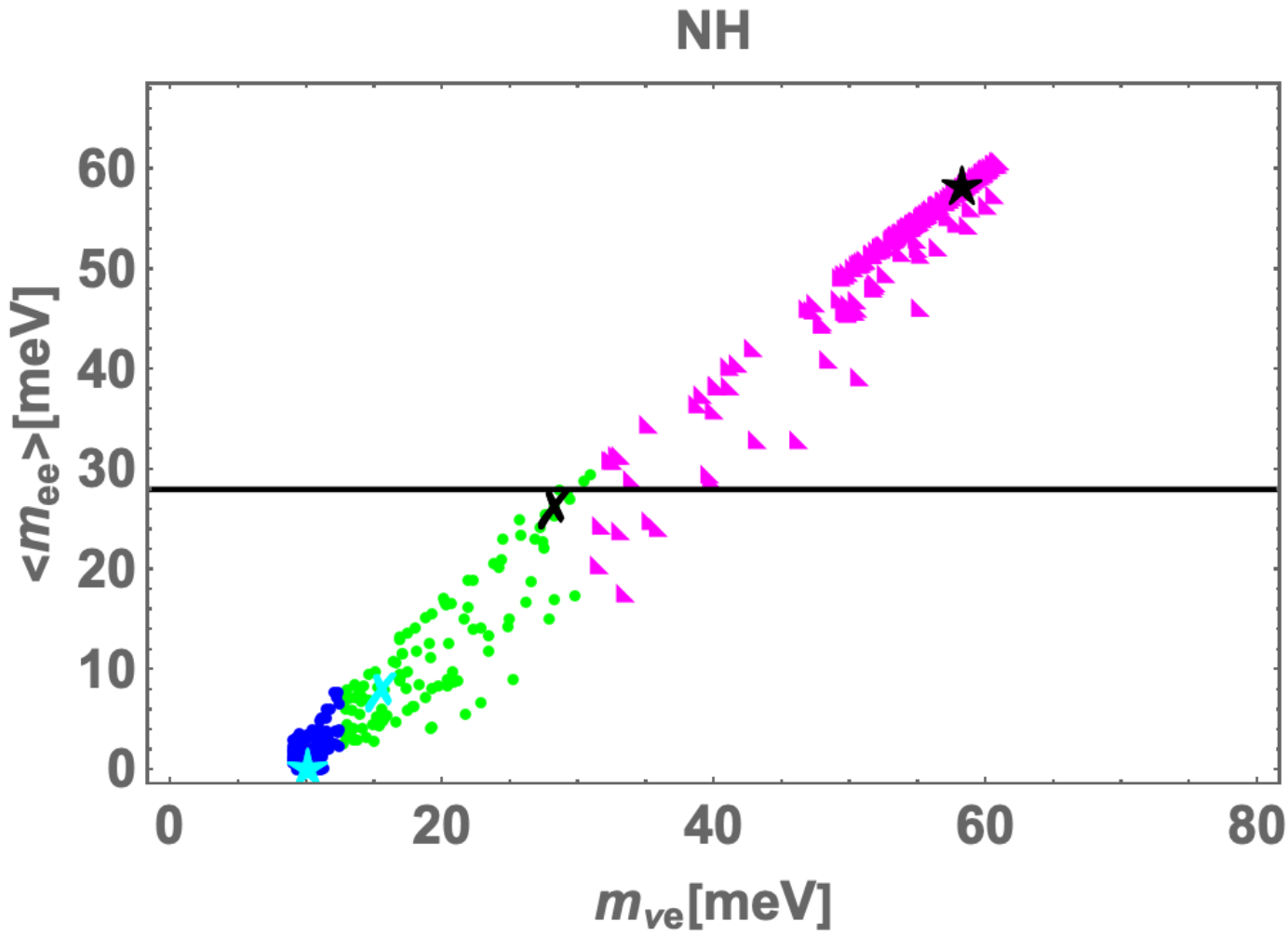} \quad
\includegraphics[width=50.0mm]{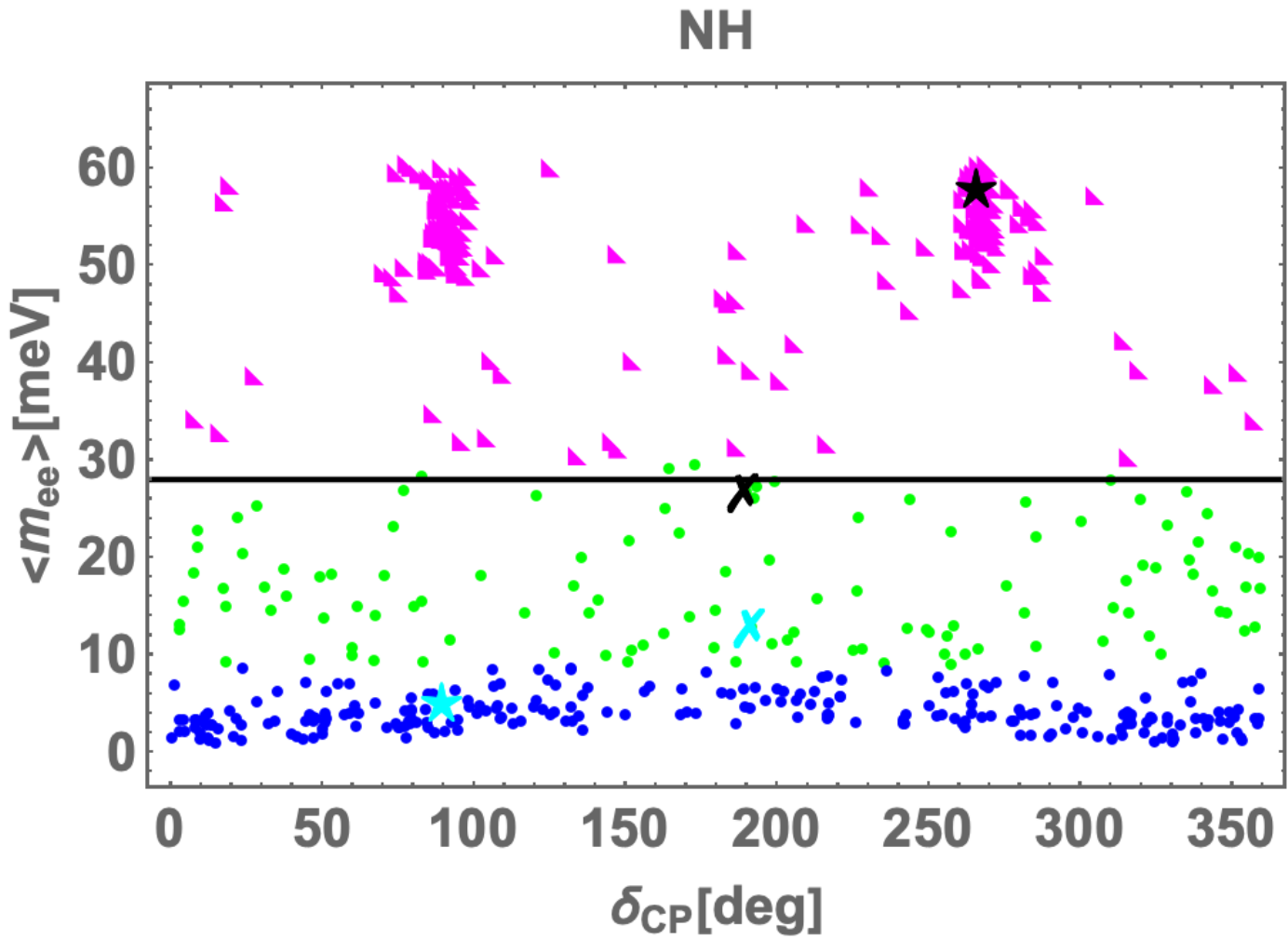} 
%%%
\caption{Allowed regions of neutrinoless double beta decay in terms of
$D_{\nu_{1}}$ (left-panel),  $D_{\nu_{e}}$ (center-panel), and  $\delta_{\rm CP}$ (right-panel).
The black dashed horizontal line indicates the current lowest upper bound from KamLAND-Zen with different estimation for nuclear matrix elements.}
  \label{fig:masses1}
\end{center}\end{figure}
%%%%%%%%%%%%%%%%%%%   
%%%%%%
In Fig.~\ref{fig:masses1}, we figure out the allowed regions of neutrinoless double beta decay in terms of
$D_{\nu_{1}}$ (left-panel),  $D_{\nu_{e}}$ (center-panel), and  $\delta_{\rm CP}$ (right-panel).
The black dashed horizontal line indicates the current lowest upper bound from KamLAND-Zen with different estimation for nuclear matrix elements.
The first two figures suggest that both  $D_{\nu_1}$ and $m_{\nu e}$ are allowed up to  60 meV when 120 meV $<\sum D_\nu\le$ 200 meV is allowed.
On the other hand, these  allowed regions fall down up to 30 meV when $\sum D_\nu\le$ 120 meV is imposed.
Moreover, 30 meV nearly corresponds to the current lowest upper bound from KamLAND-Zen.
The last figure specifically tells us that $\delta_{\rm CP}$ is localized at nearby $90^\circ$ and $270^\circ$ in case of 120 meV $<\sum D_\nu\le$ 200 meV. On these localized points, the $\langle m_{ee}\rangle$ is rather large; [50-60] meV. 
When the $\langle m_{ee}\rangle\lesssim$ 30 meV, there is no correlation and any value of $\delta_{\rm CP}$ is possible.

 %%%%%%%%%%%%%%%%%%%
\begin{figure}[tb]
\begin{center}
\includegraphics[width=50.0mm]{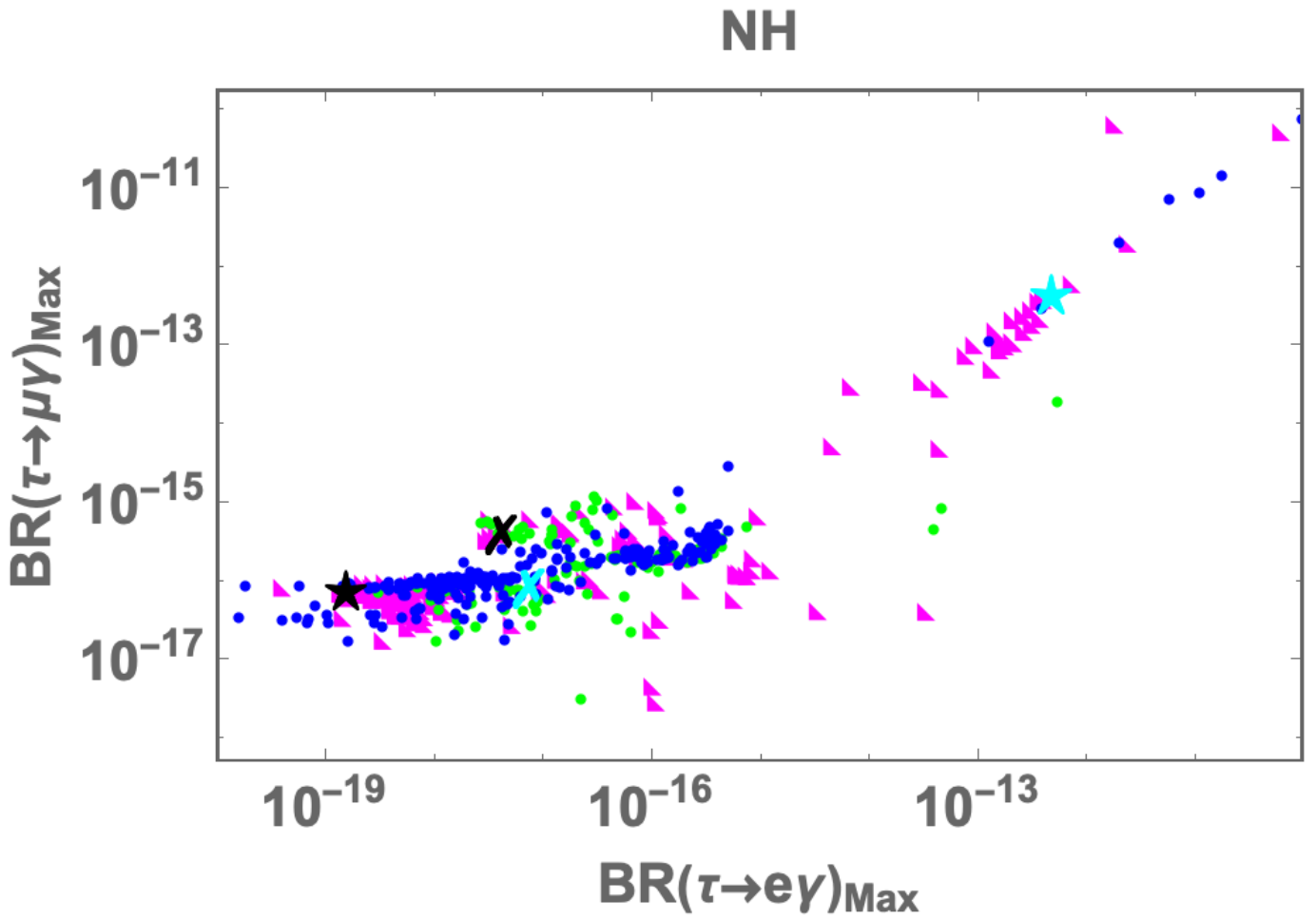} \quad
\includegraphics[width=50.0mm]{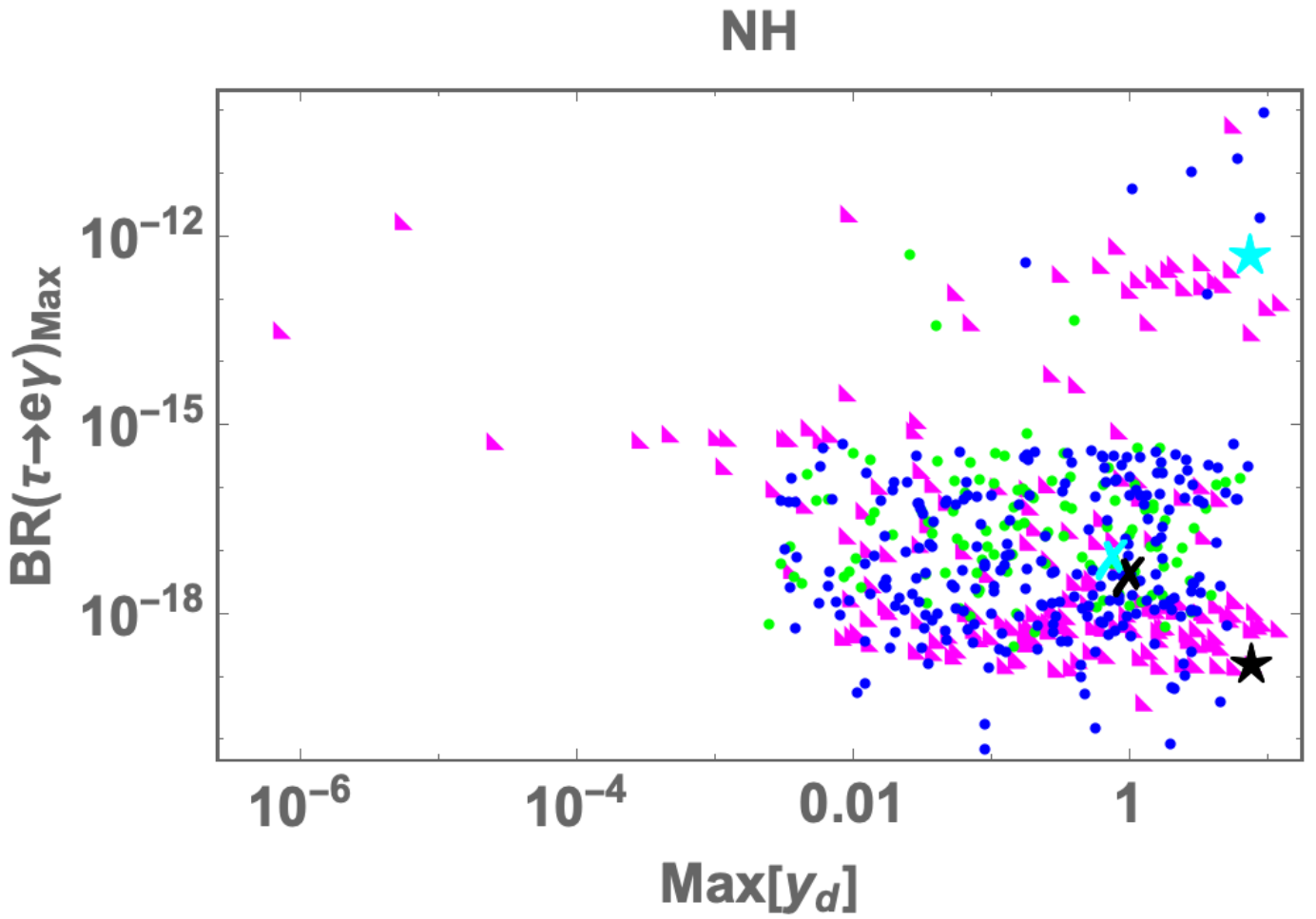} \quad
\includegraphics[width=50.0mm]{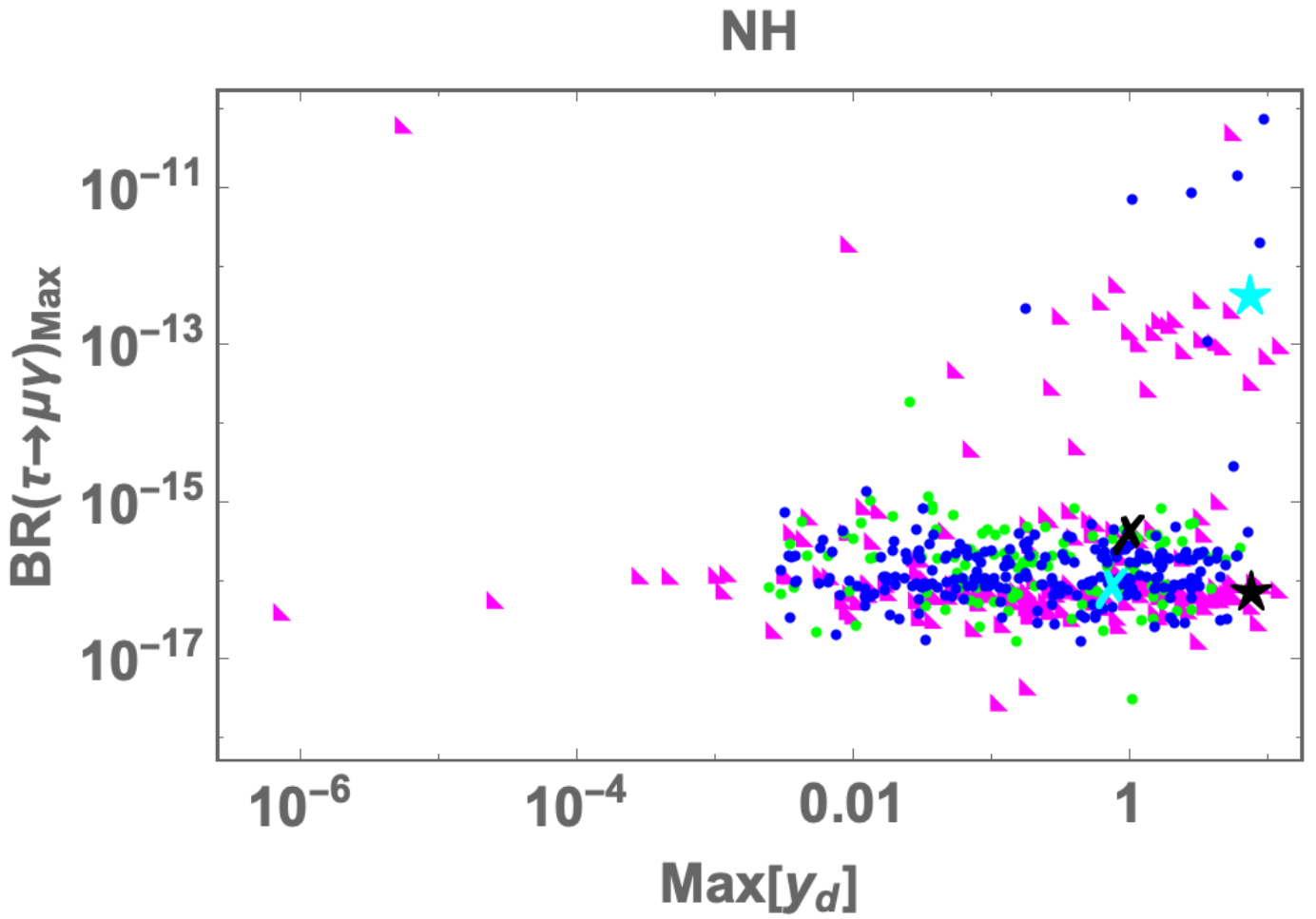} \quad
%%%
\caption{Allowed regions of maximum values of LFVs in case of NH, where BR($\mu\to e\gamma)$ is set to be $1.5\times10^{-13}$.
Each figure shows the maximum value of correlations between BR$(\tau\to e\gamma)$] and BR$(\tau\to \mu\gamma)$ (left-panel), 
 $y_d$ and BR$(\tau\to e\gamma)$ (center-panel),  and  $y_d$ and BR$(\tau\to {\mu}\gamma)$ ({right}-panel).
The color coding is consistent with that used in the neutrino oscillation plots. 
 }
  \label{fig:lfvs}
\end{center}\end{figure}
%%%%%%%%%%%%%%%%%%%   
%%%%%%
In Fig.~\ref{fig:lfvs}, we illustrate the allowed regions for the maximal LFVs  in the case of NH, where BR($\mu\to e\gamma)$ is fixed at $1.5\times10^{-13}$.
Each figure shows the maximum value of correlations between BR$(\tau\to e\gamma)$] and BR$(\tau\to \mu\gamma)$ (left-panel), 
 $y_d$ and BR$(\tau\to e\gamma)$ (center-panel),  and  $y_d$ and BR$(\tau\to {\mu}\gamma)$ (right-panel).
The color coding is consistent with that used in the neutrino oscillation plots. 
We obtain the following upper bounds:
\[
{\rm BR}(\tau\to e \gamma)\lesssim6.05\times10^{-11},\quad  {\rm BR}(\tau\to \mu \gamma)\lesssim  6.45\times10^{-11}.
\]
Although the allowed regions span a broad range in all the panels, several localized structures are observed. In particular, the typical range for the coupling $y_d$ tends to be concentrated within $[0.01, 10]$.

 %%%%%%%%%%%%%%%%%%%
\begin{figure}[tb]
\begin{center}
\includegraphics[width=77.0mm]{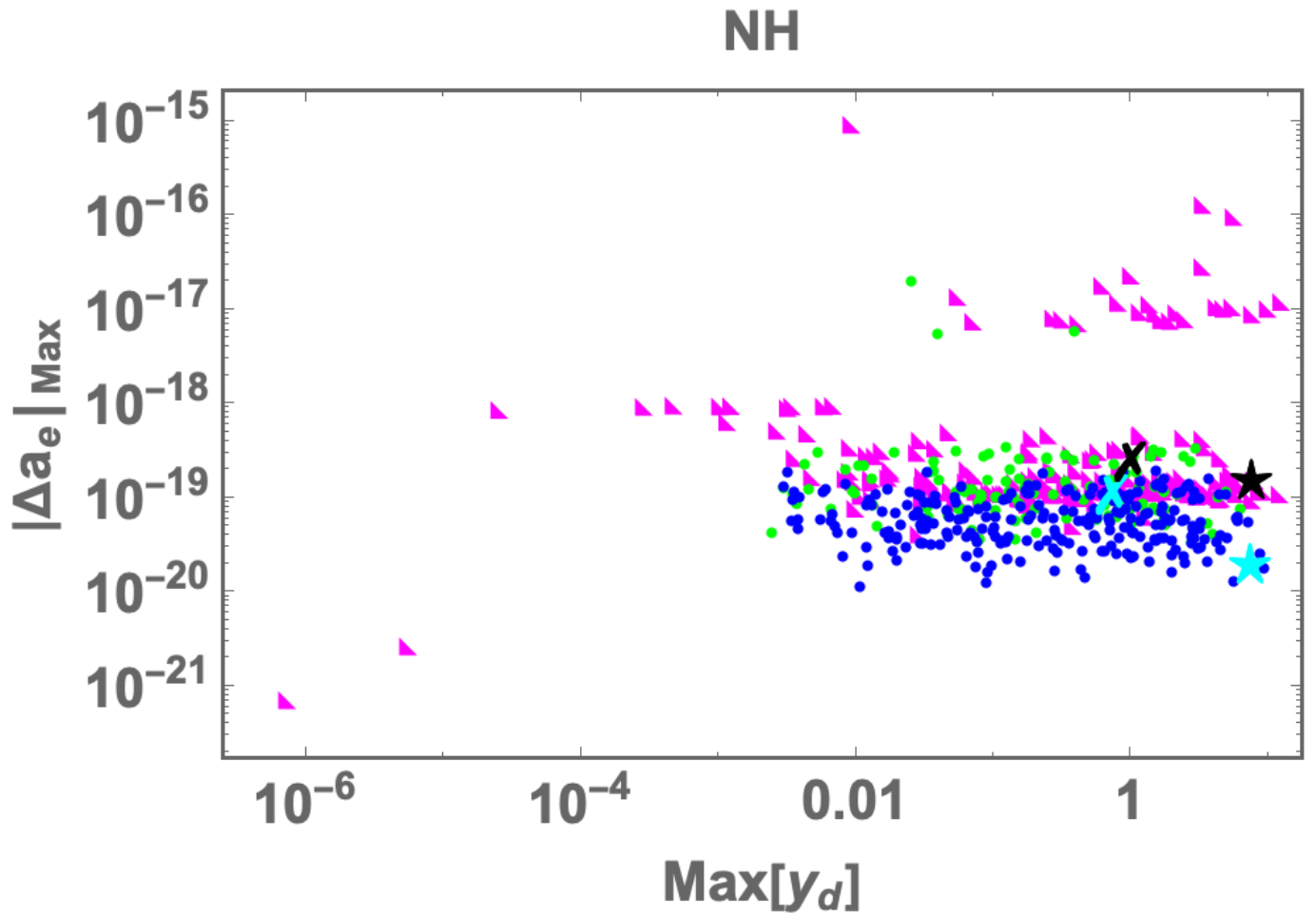} \quad
\includegraphics[width=77.0mm]{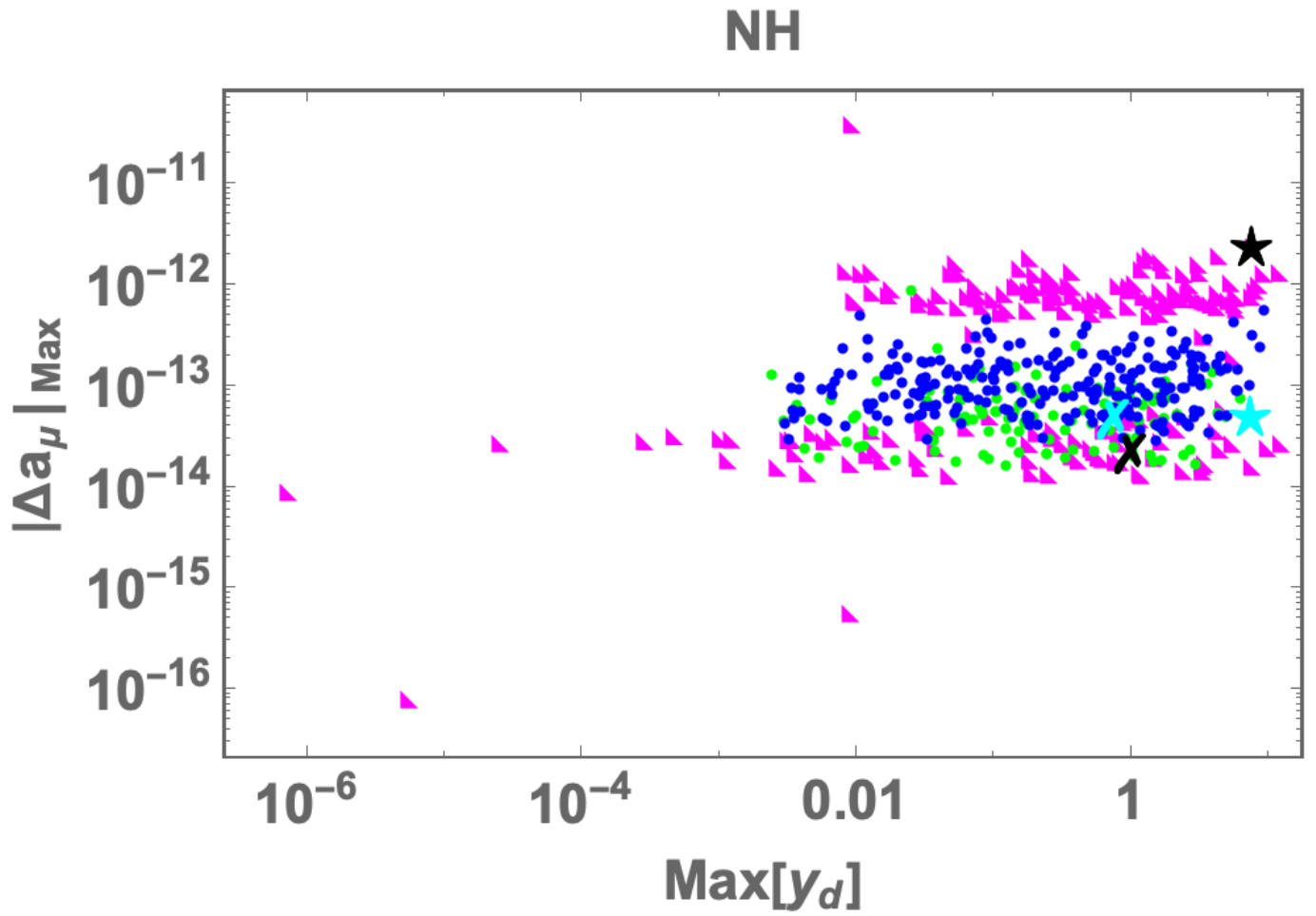} \quad
%%%
\caption{Allowed regions of maximum values for $\Delta a_e$ and $\Delta a_\mu$ in terms of $y_d$ in case of NH, where BR($\mu\to e\gamma)$ is fixed at $1.5\times10^{-13}$.
The color coding is consistent with that used in the neutrino oscillation plots. 
 }
  \label{fig:aell}
\end{center}\end{figure}
%%%%%%%%%%%%%%%%%%%   
%%%%%%
In Fig.~\ref{fig:aell}, we illustrate the allowed regions of maximum values for $\Delta a_e$ and $\Delta a_\mu$ in terms of maximal $y_d$.
The color coding is consistent with that used in the neutrino oscillation plots. 
We obtain the following upper bounds:
\[
\Delta a_e \lesssim9.10\times10^{-16},\quad  \Delta a_\mu\lesssim  3.84\times10^{-11}.
\]
Both the anomalous magnetic dipole moments are within the range of the current experimental results.

%%%%%%%%%%%%%%%%%%%%%%%%%%%%%%%%%%%%%%%%%%%%%%%%%%%
\begin{table}[tb]
	\centering
	\begin{tabular}{|c|c|c|} \hline 
		\rule[14pt]{0pt}{0pt}	${\rm NH}$  &  $X_R\ {\rm DM} $    &    $f\ {\rm DM} $ \\ \hline 
		\rule[14pt]{0pt}{0pt}	$\sqrt{\chi^2}$  &  $2.06$    &    $4.14621$ \\ \hline 
		\rule[14pt]{0pt}{0pt}	
		$\tau$&   $ -0.0746 + 2.82 i $  & $0.186 + 1.88 i$    \\ 
%		\rule[14pt]{0pt}{0pt}
%		$[\frac{m_{H_1}}{\rm GeV},\frac{m_{H_2}}{\rm GeV},\frac{m_k}{\rm GeV}]$ 
%		&$ [1826, 697.9, 226.4]$ & [705.8, 4198, 1282]     \\
		\rule[14pt]{0pt}{0pt}
		$\kappa_\nu/$GeV 	&$ 4.14\times10^{-11}$ & $3.37\times10^{-8}$  \\
		\rule[14pt]{0pt}{0pt}
		$\tilde M_{0}$ 	&$ 87.9$ & $11.8$  \\
		\rule[14pt]{0pt}{0pt}
		$\tilde y_{d_3}$ 
		&$-0.245+ 0.0262 i$ & $-0.509+ 0.183 i$   \\
		$\tilde y'_{d_3}$ 
		&$-0.736 + 0.0263 i$ & $-1.41 + 0.212 i$   \\
		\rule[14pt]{0pt}{0pt}
		$[M_3, m_f]/$GeV 
		& $[3.45, 2860]$ & $[108, 588]$   \\
		\rule[14pt]{0pt}{0pt} 
		$[m_\eta, m_S]/$GeV 
		& $[3490, 40100]$ & $[25200, 14400]$   \\
		\rule[14pt]{0pt}{0pt} 
		%%%
		$[s_{13}, s_{23}, s_{12}]$ & $[0.149, 0.713, 0.561]$	& $[0.151, 0.652, 0.557]$ \\
		\rule[14pt]{0pt}{0pt}
		$\Delta m^2_{\rm sol}\times10^5/$[meV$^2$] & $7.60$	& $7.58$ \\
		\rule[14pt]{0pt}{0pt}
		$[\delta_{CP},\alpha_{21},\alpha_{31}]/$[deg] &   [$90.1, 160, 64.5$]	&  [$191, 232, 320$] \\
		\rule[14pt]{0pt}{0pt}
		$[\sum m_i,\langle m_{ee} \rangle, m_{\nu_e}]/$[meV] &  [$65.5, 0.065, 10.2$] & [$80.3, 7.95, 15.7$]  \\ \hline 
		\rule[14pt]{0pt}{0pt}
		$y_d$ &  $1.43$ 	&  $0.768$  \\
		\rule[14pt]{0pt}{0pt}
		$\Omega_{\rm DM} h^2$ &  $0.120$ 	&  $0.121$  \\
		\hline
	\end{tabular}
	\caption{{
	Benchmark points that satisfy the constraints of the lepton sector discussed above and reproduce the observed DM relic density in case of NH.}
	The left-side is $X_R$ DM case that corresponds to the cyan star mark at all the NH figures. 
	The right-side is $f$ DM case that corresponds to the cyan cross mark at all the NH figures.  }
	\label{sample_nh}
\end{table}

\subsection{IH}

 %%%%%%%%%%%%%%%%%%%
\begin{figure}[tb]
\begin{center}
\includegraphics[width=88.0mm]{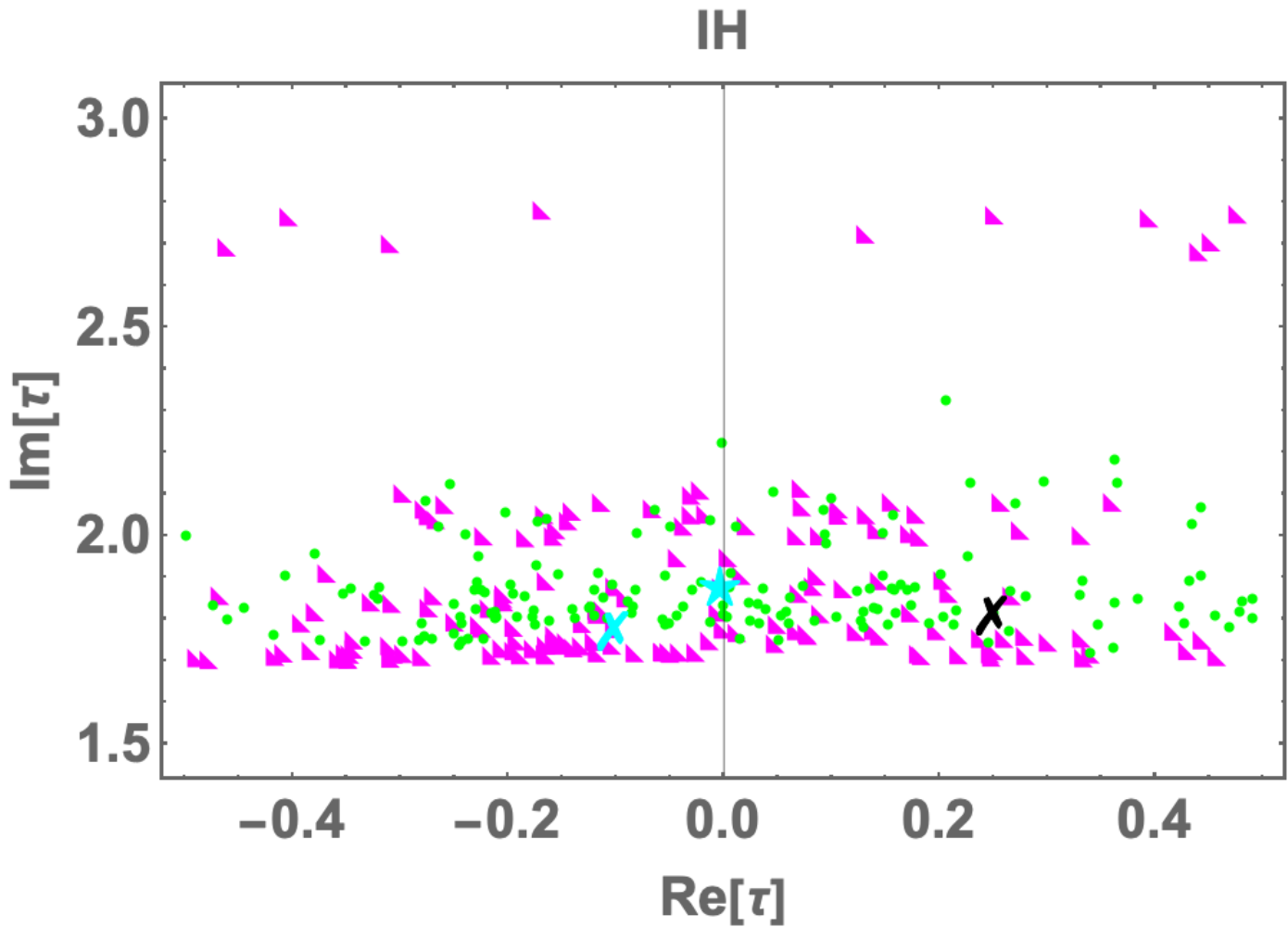} 
%%%
\caption{Allowed regions of $\tau$ within the fundamental region. }
  \label{fig:taus_ih}
\end{center}\end{figure}
%%%%%%%%%%%%%%%%%%%   
%
In Fig.~\ref{fig:taus_ih}, we figure out the allowed range of $\tau$ in cases of IH.
Re[$\tau$] runs over all the fundamental region, while Im[$\tau$] is restricted by the range of [1.7-2.8].
Moreover, Im[$\tau$] is localized by [1.7-2.1] and [2.6-2.8] in case of 120 meV$\le\sum D_\nu\le$ 200 meV.
On the other hand, the $1.7\lesssim{\rm Im}[\tau]\lesssim2.3$ is favored if $\sum D_\nu\le$ 120 meV.
Notice here that blue plots cannot appear in the case of IH, since the minimal value of $\sum D_\nu$ is about 100 meV, which is determined by its mass structure.

 %%%%%%%%%%%%%%%%%%%
\begin{figure}[tb]
\begin{center}
\includegraphics[width=88.0mm]{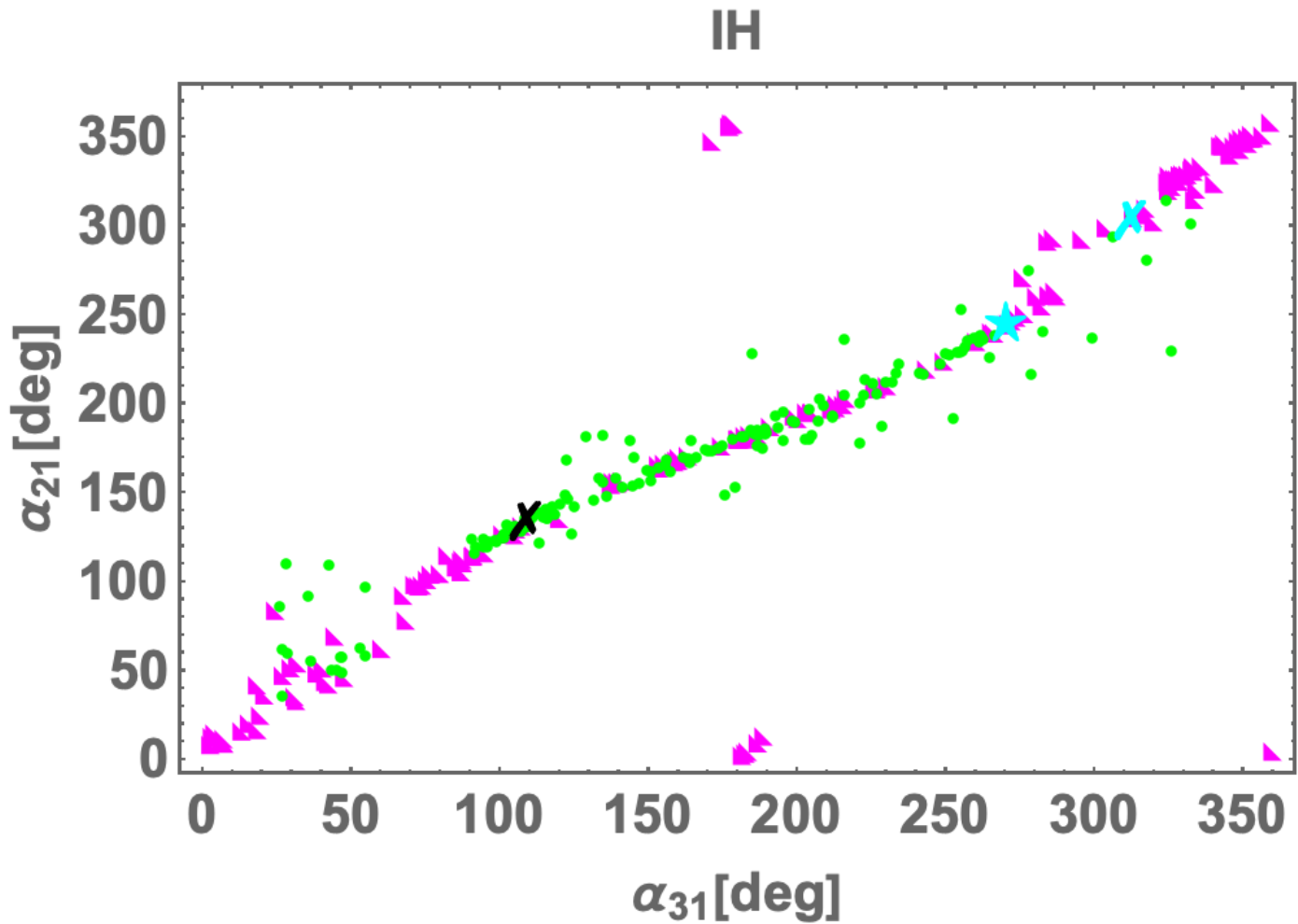} 
%%%
 \caption{Allowed regions of two Majorana phases in case of IH.
%where the figure arrangement and all legends are the same as the ones of Fig.~\ref{fig:taus}.
}
  \label{fig:majos_ih}
\end{center}\end{figure}
%%%%%%%%%%%%%%%%%%%   
%%%%%%
In Fig.~\ref{fig:majos_ih}, we figure out the allowed range of two Majorana phases in case of IH.
%where the figure arrangement and all legends are the same as the ones of Fig.~\ref{fig:taus}.
%
Although these two phases run whole the ranges, each point is nearly on the line of $\alpha_{21}\approx \alpha_{31}$ which is clearly a correlation between them.
Moreover, allowed space for $\sum D_\nu\le$ 120 meV would be narrower the one for  120 meV $<\sum D_\nu\le$ 200 meV,
and there are some islands at $\alpha_{31}\approx0^\circ, \ 180^\circ$ for 120 meV $<\sum D_\nu\le$ 200 meV.

 %%%%%%%%%%%%%%%%%%%
\begin{figure}[tb]
\begin{center}
\includegraphics[width=50.0mm]{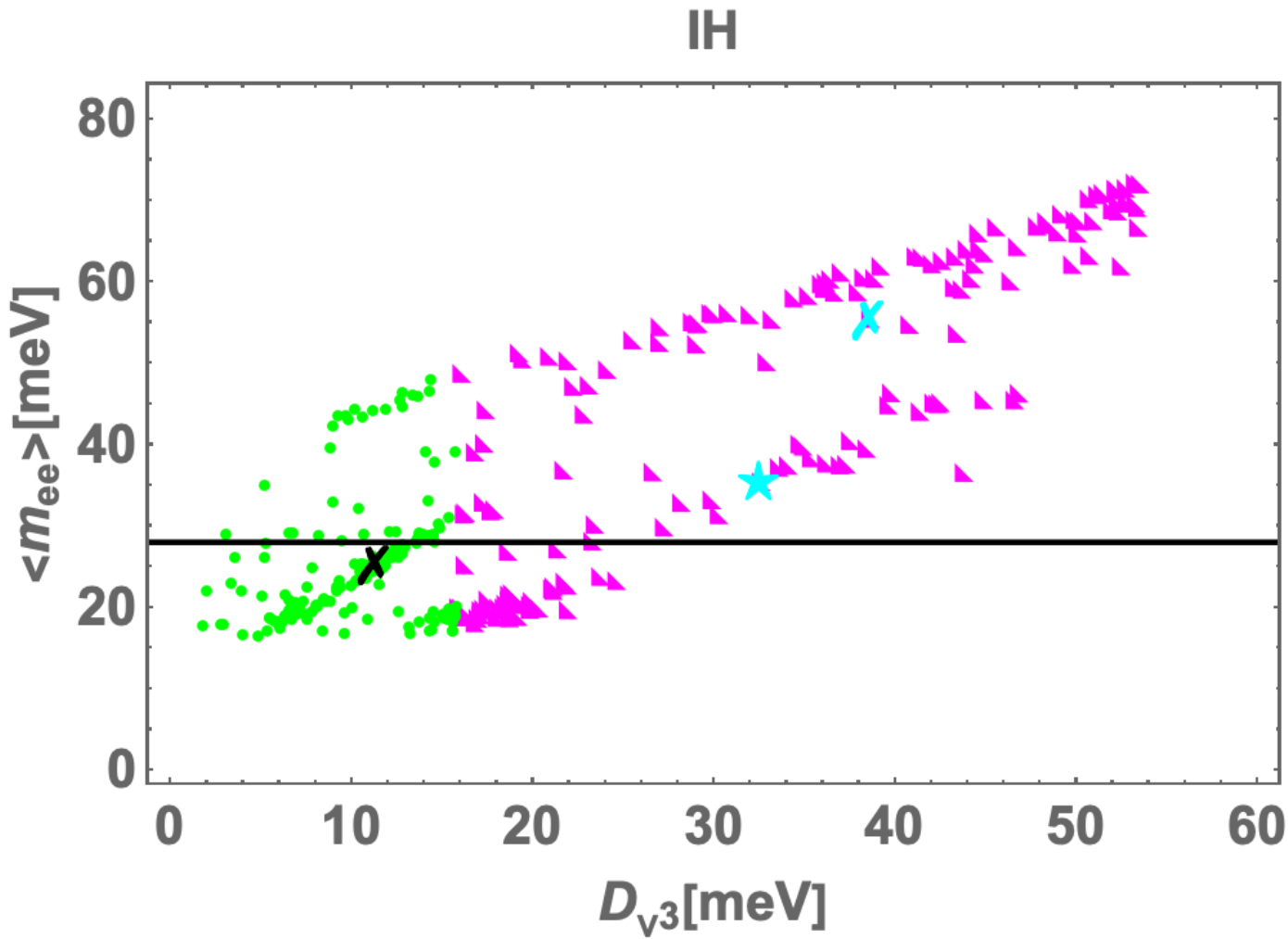} \quad
\includegraphics[width=50.0mm]{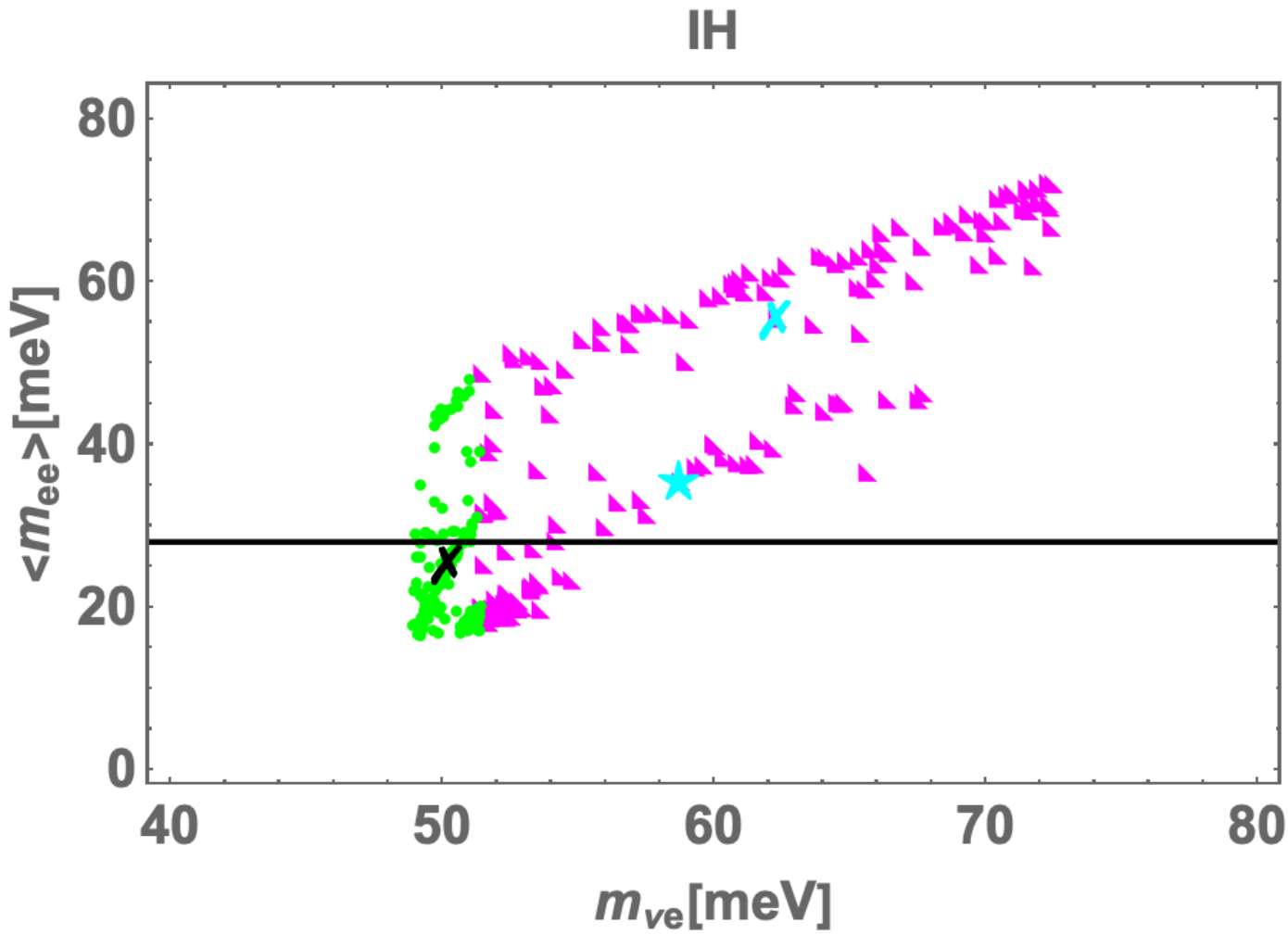} \quad
\includegraphics[width=50.0mm]{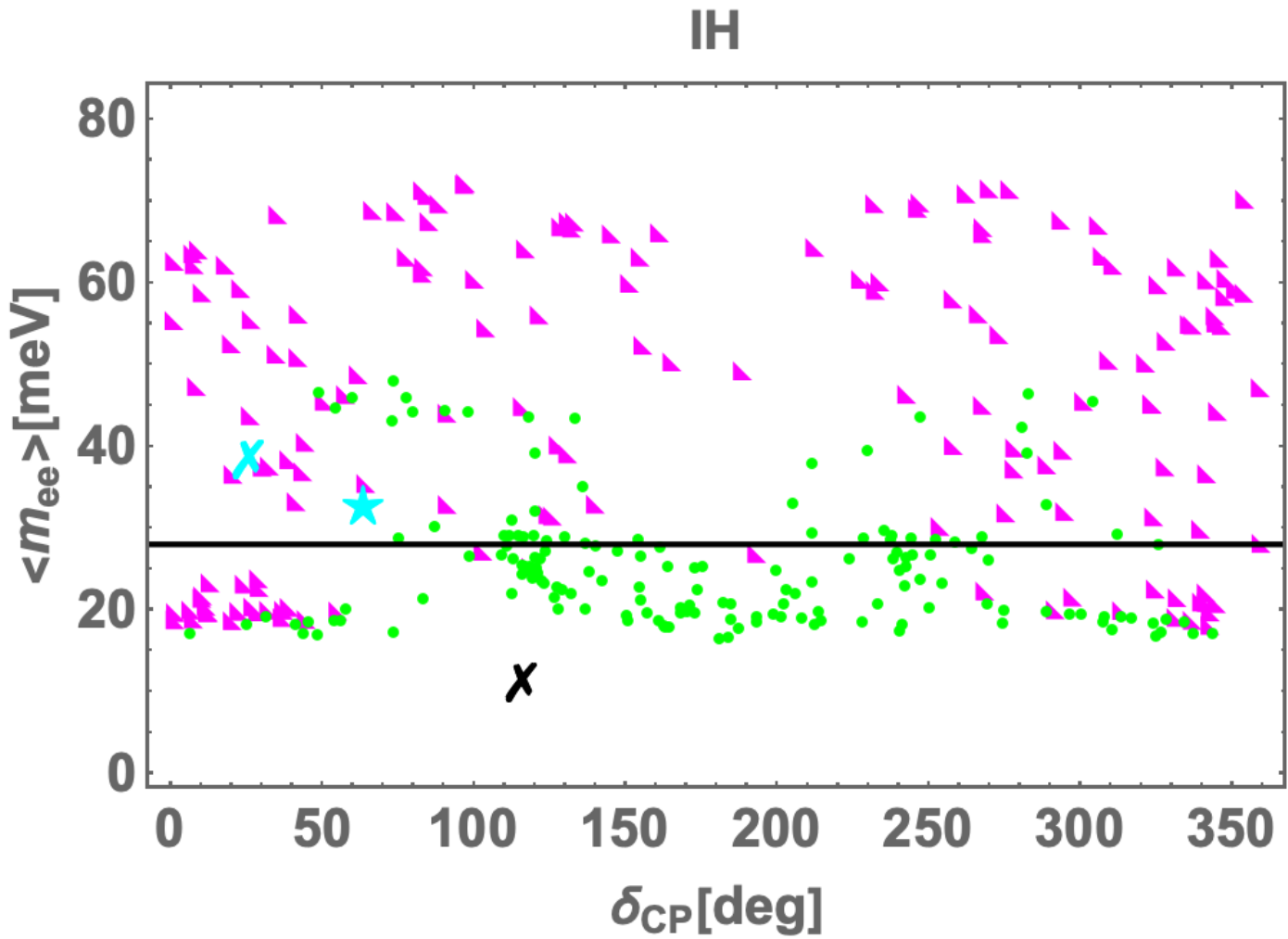} \quad
%%%
\caption{Allowed regions of neutrinoless double beta decay in terms of $D_{\nu_{3}}$ (left-panel), $D_{\nu_{e}}$ (center-panel), and  $\delta_{\rm CP}$ (right-panel).
The black dashed horizontal line indicates the current lowest upper bound from KamLAND-Zen with different estimation for nuclear matrix elements.}
  \label{fig:masses1_ih}
\end{center}\end{figure}
%%%%%%%%%%%%%%%%%%%   
%%%%%%
In Fig.~\ref{fig:masses1_ih}, we figure out the allowed regions of neutrinoless double beta decay in terms of  
 $D_{\nu_{3}}$ (left-panel),  $D_{\nu_{e}}$ (center-panel), and  $\delta_{\rm CP}$ (right-panel).
The black dashed horizontal line indicates the current lowest upper bound from KamLAND-Zen with different estimation for nuclear matrix elements.
The first two figures suggest that both  $D_{\nu_3}$ and $m_{\nu e}$ are respectively allowed up to 54 meV and $72$ meV when 120 meV $<\sum D_\nu\le$ 200 meV is taken into account.
On the other hand, these  allowed regions respectively fall down up to 16 meV and 52meV when $\sum D_\nu\le$ 120 meV is restricted.
Moreover, 30 meV nearly corresponds to the current lowest upper bound from KamLAND-Zen.
The last figure specifically tells us that $\delta_{\rm CP}$ runs whole the range.
On the other hand, $\langle m_{ee}\rangle$ is allowed by [18-48] meV for  $\sum D_\nu\le$ 120 meV and [18-73] meV for 120 meV $<\sum D_\nu\le$ 200 meV.

 %%%%%%%%%%%%%%%%%%%
\begin{figure}[tb]
\begin{center}
\includegraphics[width=50.0mm]{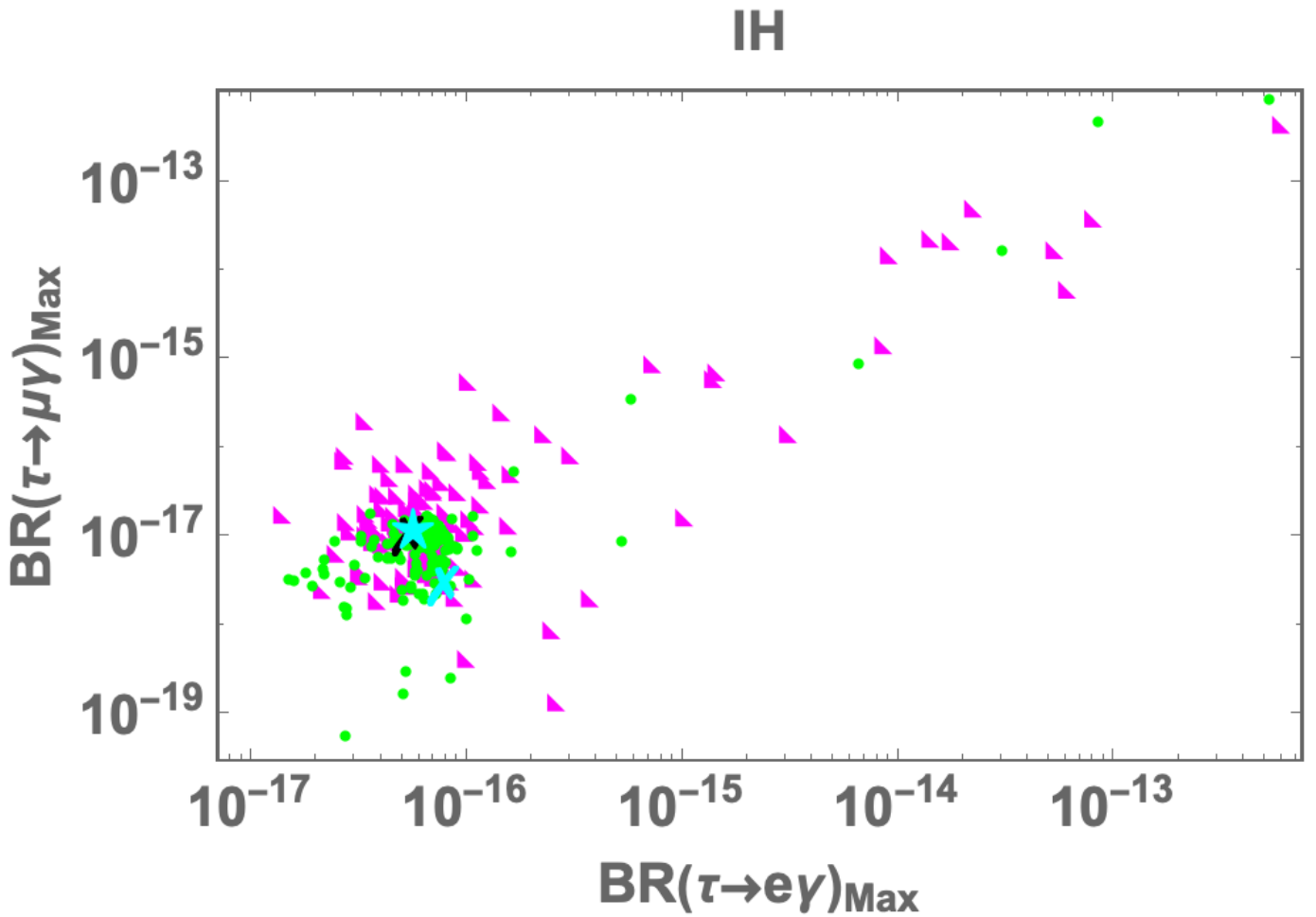} \quad
\includegraphics[width=50.0mm]{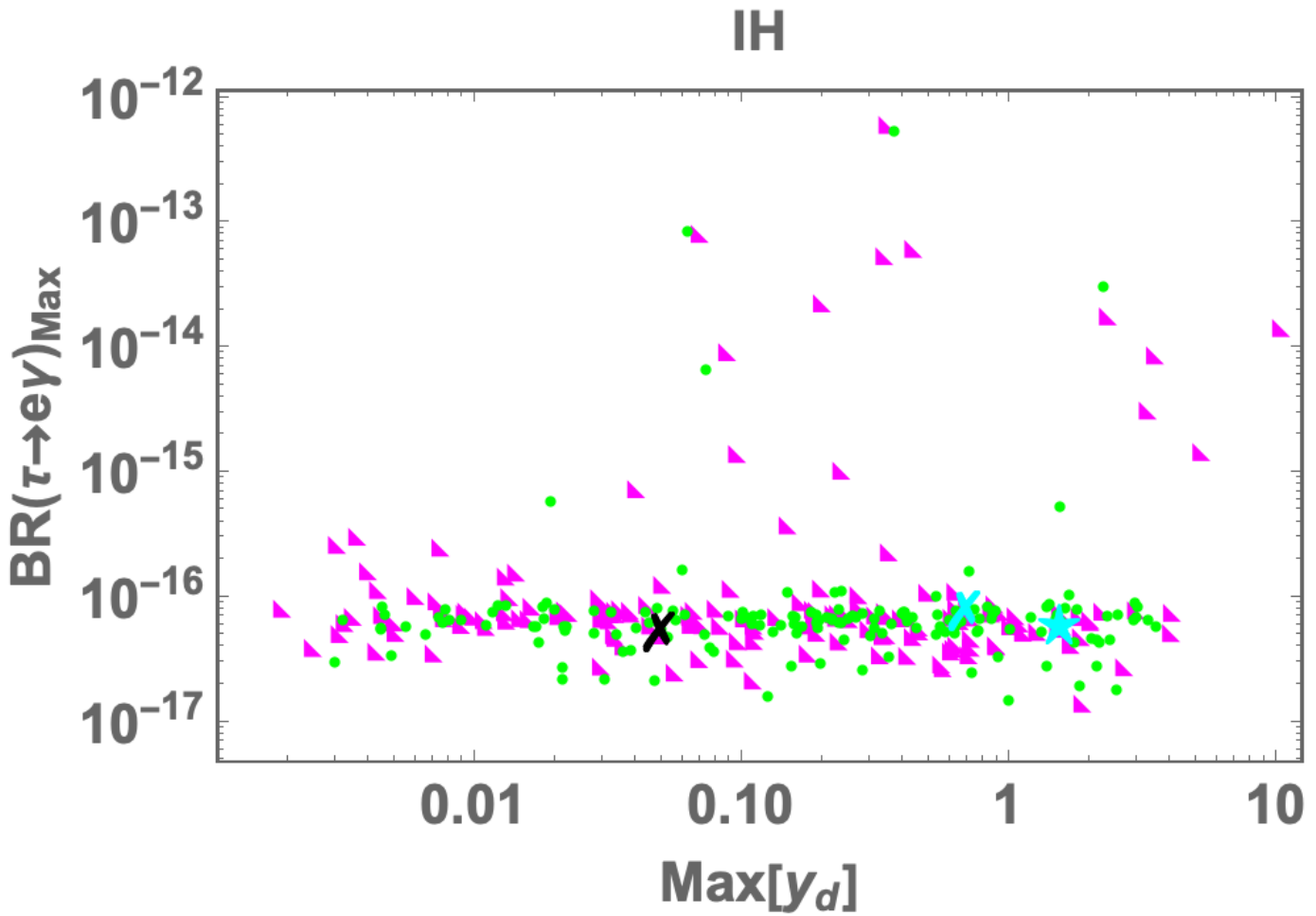} \quad
\includegraphics[width=50.0mm]{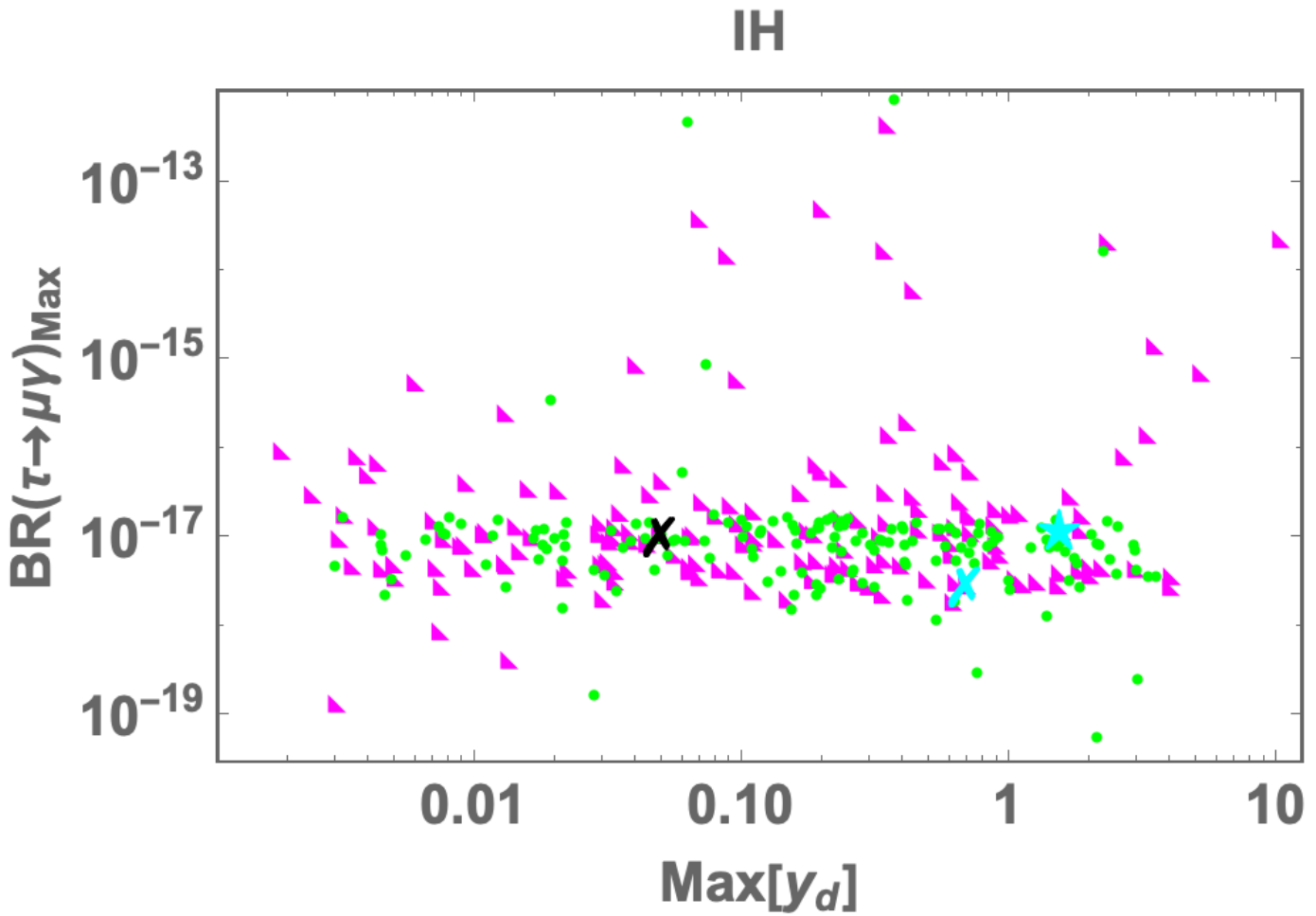} \quad
%%%
\caption{Allowed regions of maximum values of LFVs in case of IH, where BR($\mu\to e\gamma)$ is set to be $1.5\times10^{-13}$.
Each figure shows the maximum value of correlations between BR$(\tau\to e\gamma)$] and BR$(\tau\to \mu\gamma)$ (left-panel), 
 $y_d$ and BR$(\tau\to e\gamma)$ (center-panel),  and  $y_d$ and BR$(\tau\to {\mu}\gamma)$ ({right}-panel).
The color coding is consistent with that used in the neutrino oscillation plots. 
 }
  \label{fig:lfvs_ih}
\end{center}\end{figure}
%%%%%%%%%%%%%%%%%%%   
%%%%%%
In Fig.~\ref{fig:lfvs_ih}, we illustrate the allowed regions for the maximal LFVs  in the case of IH, where BR($\mu\to e\gamma)$ is fixed at $1.5\times10^{-13}$.
Each figure shows the maximum value of correlations between BR$(\tau\to e\gamma)$] and BR$(\tau\to \mu\gamma)$ (left-panel), 
 $y_d$ and BR$(\tau\to e\gamma)$ (center-panel),  and  $y_d$ and BR$(\tau\to {\mu}\gamma)$ (right-panel).
The color coding is consistent with that used in the neutrino oscillation plots. 
We obtain the following upper bounds:
\[
{\rm BR}(\tau\to e \gamma)\lesssim6.00\times10^{-13},\quad  {\rm BR}(\tau\to \mu \gamma)\lesssim  4.33\times10^{-13}.
\]
Maximal $y_d$ is rather localized than the case of NH and the typical range for the coupling $y_d$ tends to be concentrated within $[0.001, 10]$.

 %%%%%%%%%%%%%%%%%%%
\begin{figure}[tb]
\begin{center}
\includegraphics[width=77.0mm]{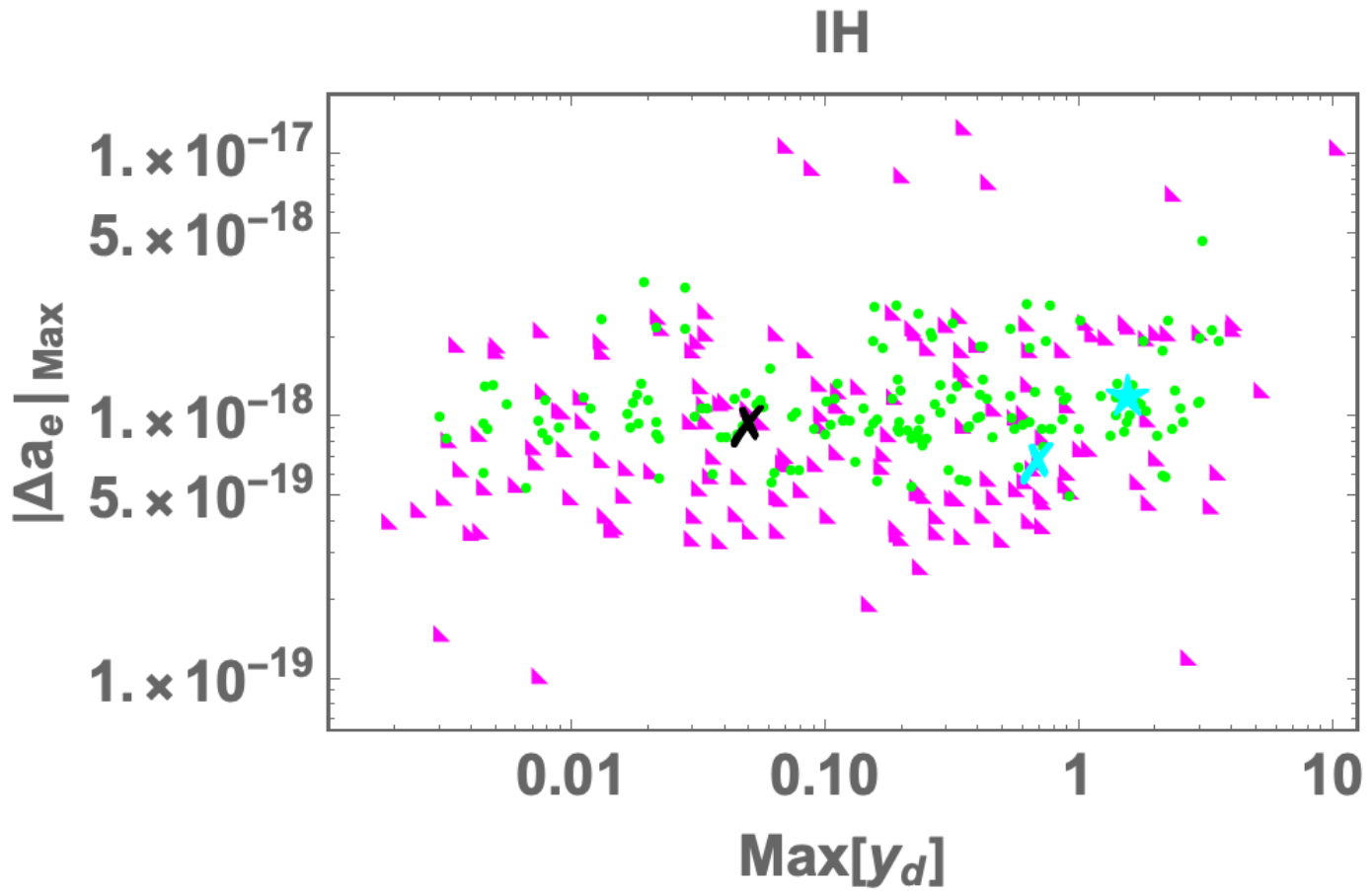} \quad
\includegraphics[width=77.0mm]{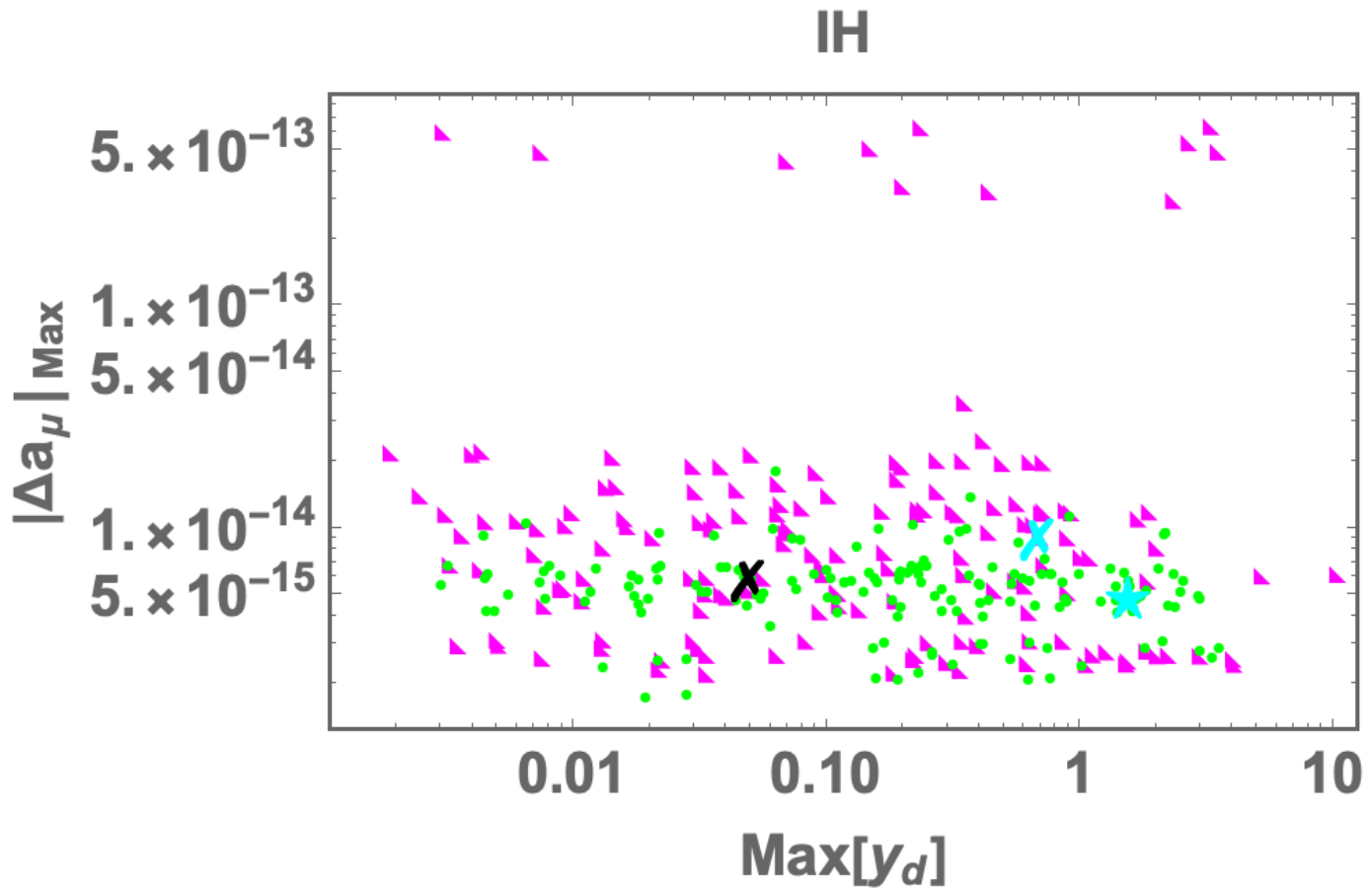} \quad
%%%
\caption{Allowed regions of maximum values for $\Delta a_e$ and $\Delta a_\mu$ in terms of $y_d$ in case of IH, where BR($\mu\to e\gamma)$ is fixed at $1.5\times10^{-13}$.
The color coding is consistent with that used in the neutrino oscillation plots. 
 }
  \label{fig:aell_ih}
\end{center}\end{figure}
%%%%%%%%%%%%%%%%%%%   
%%%%%%
In Fig.~\ref{fig:aell_ih}, we illustrate the allowed regions of maximum values for $\Delta a_e$ and $\Delta a_\mu$ in terms of maximal $y_d$.
The color coding is consistent with that used in the neutrino oscillation plots. 
We obtain the following upper bounds:
\[
\Delta a_e \lesssim1.27\times10^{-17},\quad  \Delta a_\mu\lesssim  6.36\times10^{-13}.
\]
Both the  electron and muon anomalous magnetic dipole moments are within the range of the current experimental results.
In contrast to the NH case, the maximum predicted values for the two LFV observables and $\Delta a_\mu$ are suppressed by two orders of magnitude in the IH.
However, the electron anomalous magnetic moment remains of the same order of magnitude, $10^{-16}$. 

%%%%%%%%%%%%%%%%%%%%%%%%%%%%%%%%%%%%%%%%%%%%%%%%%%%
\begin{table}[tb]
	\centering
	\begin{tabular}{|c|c|c|} \hline 
		\rule[14pt]{0pt}{0pt}	${\rm IH}$  &  $X_R\ {\rm DM} $    &    $f\ {\rm DM} $ \\ \hline 
		\rule[14pt]{0pt}{0pt}	$\sqrt{\chi^2}$  &  $2.72$    &    $3.28$ \\ \hline 
		\rule[14pt]{0pt}{0pt}	
		$\tau$&   $ -0.00243 + 1.88 i \, i$  & $-0.102 + 1.78 i$    \\ 
%		\rule[14pt]{0pt}{0pt}
%		$[\frac{m_{H_1}}{\rm GeV},\frac{m_{H_2}}{\rm GeV},\frac{m_k}{\rm GeV}]$ 
%		&$ [1826, 697.9, 226.4]$ & [705.8, 4198, 1282]     \\
		\rule[14pt]{0pt}{0pt}
		$\kappa_\nu/$GeV 	&$ 2.45\times10^{-10}$ & $3.19\times10^{-11}$  \\
		\rule[14pt]{0pt}{0pt}
		$\tilde M_{0}$ 	&$3.22$ & $16.6$  \\
		\rule[14pt]{0pt}{0pt}
		$\tilde y_{d_3}$ 
		&$-0.687 + 0.0137 i$ & $ -1.24 + 0.501 i$   \\
		$\tilde y'_{d_3}$ 
		& $1.49 -0.0239 i$ & $ -2.93 + 0.746 i$   \\
		\rule[14pt]{0pt}{0pt}
		$[M_3, m_f]/$GeV 
		& $[15.6, 37.5]$ & $[ 28.2, 182]$   \\
		\rule[14pt]{0pt}{0pt} 
		$[m_\eta, m_S]/$GeV 
		& $[55000, 68.5]$ & $[ 46400, 892]$   \\
		\rule[14pt]{0pt}{0pt} 
		%%%
		$[s_{13}, s_{23}, s_{12}]$ & $[ 0.1504, 0.745, 0.556]$	& $[0.150, 0.702, 0.555]$ \\
		\rule[14pt]{0pt}{0pt}
		$\Delta m^2_{\rm sol}\times10^5/$[meV$^2$] & $ 7.54$	& $ 7.53$ \\
		\rule[14pt]{0pt}{0pt}
		$[\delta_{CP},\alpha_{21},\alpha_{31}]/$[deg] &   [$ 64.3, 245, 271$]	&  [$26.5, 305, 313$] \\
		\rule[14pt]{0pt}{0pt}
		$[\sum m_i,\langle m_{ee} \rangle, m_{\nu_e}]/$[meV] &  [$151,35.5, 58.8 $] & [$ 164, 55.5, 62.3$]   \\ \hline 
		\rule[14pt]{0pt}{0pt}
		$y_d$ &  $1.27 $ 	&  $ 0.699$  \\
		\rule[14pt]{0pt}{0pt}
		$\Omega_{\rm DM} h^2$ &  $0.120$ &  $0.121$  \\
		\hline
	\end{tabular}
	\caption{Benchmark points that satisfy the constraints of the lepton sector discussed above and reproduce the observed DM relic density in case of IH.
	The left-side is $X_R$ DM case that corresponds to the cyan star mark at all the IH figures. 
	The right-side is $f$ DM case that corresponds to the cyan cross mark at all the IH figures.  }	\label{sample_ih}
\end{table}

%%%%%%%%%%%%%%%%%%%%
\section{Summary and discussion}
\label{sec:conclusion}

In this paper, we have proposed a novel extension of the Ma model where the active neutrino masses are generated at the two-loop level. To govern the flavor structure and ensure the stability of dark matter (DM) without introducing any ad-hoc discrete symmetries, we have employed the non-holomorphic modular $A_4$ symmetry. This elegant framework not only naturally explains the extreme smallness of neutrino masses through the two-loop suppression and the radiative generation of the effective quartic coupling, but also provides a rich phenomenology linking the lepton flavor sector with DM.
We have performed a comprehensive $\chi^2$ global analysis of the lepton sector, incorporating the latest neutrino oscillation data (NuFit 6.1), charged-lepton masses, charged lepton flavor violation (cLFV) constraints, and lepton anomalous magnetic dipole moments. Our numerical analysis reveals highly predictive correlations among the modular parameter $\tau$, the Majorana CP phases, and the neutrinoless double beta decay effective mass $\langle m_{ee}\rangle$.
For the $X_R$ DM, we have identified viable benchmark points for both normal and inverted mass hierarchies that successfully satisfy all current experimental bounds. For the $f$ DM, we have also found benchmark points that satisfy the constraints of the lepton sector and reproduce the observed relic density, but they are excluded by the direct detection bound.
Regarding the DM phenomenology, we investigated two fermionic DM candidates: $X_R$ (the lightest right-handed neutrino mass eigenstate) and the newly introduced neutral fermion $f$.
We demonstrated that the $X_R$ DM scenario can naturally reproduce the observed relic density via the coannihilation mechanism with the next-to-lightest state $\psi_{R_2}$ %$\psi_{R_2}$​, 
while its direct and indirect detection signals are suppressed. For the $f$ DM, reproducing the observed relic density while evading the direct detection bounds requires either a heavy $f$ annihilating through $f f \to HH$, which is difficult to realize as the DM, the resonant annihilation at $m_f \simeq m_h/2$, or a non-thermal production mechanism. Therefore, $X_R$ is a more promising candidate for thermally produced DM in this model.
A more detailed exploration of the $f$ DM parameter space is left for future work.
Finally, let us comment on the cosmological bound on the sum of neutrino masses $\sum D_\nu$ %$\sum D_\nu$ 
. While the standard $\Lambda$CDM cosmology imposes a stringent upper limit ($\sum D_\nu \lesssim$ 120 meV), our model allows for regions where $\sum D_\nu$ exceeds this bound. However, as massive neutrinos in our model interact with the DM sector, their free-streaming nature in the early universe could be modified. Such non-standard neutrino-DM interactions have the potential to relax the cosmological upper bound, thereby alleviating the tension with terrestrial oscillation data and allowing for a heavier neutrino mass spectrum predicted in some of our benchmark points.
In conclusion, the non-holomorphic modular $A_4$ symmetric two-loop Ma model presented here offers a highly predictive and theoretically motivated framework. The specific predictions for cLFV processes, $\langle m_{ee}\rangle$, and the DM annihilation signatures provide clear targets for upcoming experiments, making this model a compelling candidate for physics beyond the Standard Model.

%%%%%%%%%%%%%%%%%%%%%%%%%%%%%%%%%%%
\section*{Acknowledgments}
%\vspace{0.3cm}
 H.O. is supported by Zhongyuan Talent (Talent Recruitment Series) Foreign Experts Project. 
 K.I.N. is supported in part by JSPS KAKENHI Grant Numbers JP24K07061 and JP24H02244.
%%%%%%%%%%%%%%%%%%%%%%%%%%%%%%%%%%%

\appendix
\section{Concrete $A_4$ modular forms}
Here, we explicitly provide $A_4$ modular forms in term of $q\equiv e^{2\pi i\tau}$ expansion~\cite{Qu:2024rns},
restricting ourselves to listing only those forms that are used in this paper; $Y^{(0)}_3,\ Y^{(0)}_1,\ Y^{(-2)}_1$.
$Y^{(0)}_3\equiv [y_1,y_2,y_3]^T$ is given as follows:
\begin{align}
y_1& = y -\frac{3 e^{-4\pi y}}{\pi q}
 -\frac{9 e^{-8\pi y}}{2\pi q^2}
  -\frac{e^{-12\pi y}}{\pi q^3}
   -\frac{21 e^{-16\pi y}}{4\pi q^4}
    -\frac{18 e^{-20\pi y}}{5\pi q^5}
     -\frac{3 e^{-24\pi y}}{2\pi q^6} + \cdots\nn\\
     &-\frac{9\ln3}{4\pi} -\frac{3q}{\pi}
      -\frac{9q^2}{2\pi} -\frac{q^3}{\pi} -\frac{21q^4}{4\pi}
       -\frac{18q^5}{5\pi} -\frac{3q^6}{2\pi} +\cdots,\\
       %%%%%%%%%%%%%%%%%%%%%%%%%%%%%%%%%%%
y_2& = \frac{27q^{1/3} e^{\pi y/3}}{\pi}
\left(\frac{e^{-3\pi y}}{4 q}
 +\frac{e^{-7\pi y}}{5 q^2}
  +\frac{5 e^{-11\pi y}}{16 q^3}
   +\frac{2 e^{-15\pi y}}{11 q^4}
    +\frac{2 e^{-19\pi y}}{7 q^5}
     +\frac{3 e^{-23\pi y}}{17 q^6} + \cdots\right)\nn\\
     &+\frac{9 q^{1/3}}{2\pi}\left(1+\frac{7q}{4}
      +\frac{8q^2}{7} +\frac{9q^3}{5} +\frac{14 q^4}{13}
       +\frac{31q^5}{16} + \frac{20 q^6}{19} +\cdots\right),\\
       %%%%%%%%%%%%%%%%%%%%%%%%%%%%%%%%%%%
y_3& = \frac{9 q^{2/3} e^{2\pi y/3}}{2 \pi}
\left(\frac{e^{-2\pi y}}{q}
 +\frac{7e^{-6\pi y}}{4 q^2}
  +\frac{8 e^{-10\pi y}}{7 q^3}
   +\frac{9 e^{-14\pi y}}{5 q^4}
    +\frac{14 e^{-18\pi y}}{13 q^5}
     +\frac{31 e^{-22\pi y}}{16 q^6} + \cdots\right)\nn\\
     &+\frac{27 q^{2/3}}{\pi}\left(\frac14+\frac{q}{5}
      +\frac{5q^2}{16} +\frac{2 q^3}{11} +\frac{2 q^4}{7}
       +\frac{3 q^5}{17} + \frac{21 q^6}{20} +\cdots\right),
\end{align}
where $y\equiv {\rm Im}[\tau]$.
\\
 $Y^{(0)}_1$ is nothing but 1.
 \\
The singlet with modular weight $-2$; $Y^{(-2)}_1$, is given by
\begin{align}
Y^{(-2)}_1& = \frac{y^3}3 -\frac{15 \Gamma_3(4\pi y)}{4\pi^3 q}
 -\frac{135 \Gamma_3(8\pi y)}{32\pi^3 q^2}
  -\frac{35 \Gamma_3(12\pi y)}{9\pi^3 q^3}
    + \cdots\nn\\
     &-\frac{\pi}{12}\frac{\zeta(3)}{\zeta(4)} 
     -\frac{15q}{2\pi^3}
      -\frac{135 q^2}{16\pi^3} -\frac{70 q^3}{9\pi^3} 
      -\frac{1095 q^4}{128\pi^3}
       -\frac{189 q^5}{25\pi^3} -\frac{35 q^6}{4\pi^3} +\cdots,
\end{align}
where $\Gamma_3(z)= (z^2+2z+2)e^{-z}$
and
\[
\zeta(s) = \sum_{n=1}^{\infty} n^{-s}
\]
is the Riemann zeta function; thus $\zeta(3) \approx 1.20206$ (Apéry's constant) and $\zeta(4) = \pi^4/90$.

\bibliography{ctma4.bib}
\end{document}